%% file: main.tex
\documentclass[11pt]{article}
\input{preamble}

\title{A Dichotomy for Complex-Valued Holant Problems on~Every~Finite~Domain}
\author{Yuxuan Zhou\thanks{Key Laboratory of System Software (Chinese Academy of Sciences), Beijing, China}\textsuperscript{\phantom{\ensuremath{\ast}},\,}\thanks{State Key Laboratory of Computer Science, Institute of Software, Chinese Academy of Sciences, Beijing, China}\textsuperscript{\phantom{\ensuremath{\dagger}},\,}\thanks{University of Chinese Academy of Sciences, Beijing 100080, China}\textsuperscript{\phantom{\ensuremath{\ddagger}}}\\
  \href{mailto:zhouyx@ios.ac.cn}{\texttt{zhouyx@ios.ac.cn}}}
\date{}

\begin{document}
\maketitle
\input{sec/0_abstract}

\begingroup
\setcounter{tocdepth}{1}
\tableofcontents
\endgroup
\clearpage

\input{sec/1_intro}

\input{sec/2_methods}

\input{sec/3_channels}
\input{sec/3_criterion}
\input{sec/3_hardness}
\input{sec/3_covers}

\input{sec/4_pauli}
\input{sec/4_recovery}

\input{sec/5_orbits}
\input{sec/5_weights}
\input{sec/5_phases}
\input{sec/5_flow}
\input{sec/5_flags}
\input{sec/5_descent}

\input{sec/6_evaluation}
\input{sec/6_main}

\input{sec/7_criterion}
\input{sec/7_recognition}
\input{sec/7_classes}

\appendix
\input{appendix/A_polynomial}

\bibliographystyle{plain}
{\small\raggedright
\let\originalthebibliography\thebibliography
\renewcommand{\thebibliography}[1]{\originalthebibliography{#1}\addcontentsline{toc}{section}{References}\setlength{\itemsep}{2.25pt}\setlength{\parskip}{0pt}\clubpenalty=10000\widowpenalty=10000}
\bibliography{references}}
\end{document}

%% file: preamble.tex
\usepackage[margin=1in]{geometry}
\usepackage[T1]{fontenc}
\usepackage{lmodern,amsmath,amssymb,amsthm,mathtools,mathrsfs}
\usepackage{etoolbox,microtype,booktabs,array,enumitem,xcolor}
\usepackage{tikz}
\definecolor{articleblue}{RGB}{20,61,108}
\usepackage[breaklinks=true,colorlinks=true,allcolors=articleblue]{hyperref}
\usepackage{bookmark}
\bookmarksetup{depth=3,numbered,open,openlevel=1}
\hypersetup{pdftitle={A Dichotomy for Complex-Valued Holant Problems on Every Finite Domain},
  pdfauthor={Yuxuan Zhou}, pdfsubject={Counting complexity and tensor networks}}
\setlist{topsep=4pt,itemsep=2.4pt,parsep=1pt,leftmargin=*}
\setlist[enumerate,1]{label=\textup{(\roman*)}}
\allowdisplaybreaks[2]
\theoremstyle{plain}
\newtheorem{theorem}{Theorem}[section]
\newtheorem{lemma}[theorem]{Lemma}
\newtheorem{prop}[theorem]{Proposition}
\newtheorem{cor}[theorem]{Corollary}
\theoremstyle{definition}
\newtheorem{definition}[theorem]{Definition}

\newcommand{\F}{\mathcal F}

\newcommand{\A}{\mathcal A}
\newcommand{\C}{\mathbb C}
\newcommand{\R}{\mathbb R}
\newcommand{\Q}{\mathbb Q}
\newcommand{\Z}{\mathbb Z}
\newcommand{\FF}{\mathbb F}
\newcommand{\alg}{\overline{\mathbb Q}}
\newcommand{\Fq}{\mathbb F_q}
\newcommand{\T}{\mathsf T}
\newcommand{\FP}{\mathsf{FP}}
\newcommand{\sharpP}{\#\mathsf P}
\newcommand{\id}{\mathrm{id}}
\newcommand{\ol}[1]{\overline{#1}}

\DeclareMathOperator{\Hol}{Holant}

\DeclareMathOperator{\Span}{span}
\DeclareMathOperator{\supp}{supp}
\DeclareMathOperator{\im}{im}
\DeclareMathOperator{\rank}{rank}
\DeclareMathOperator{\diag}{diag}
\DeclareMathOperator{\tr}{tr}
\DeclareMathOperator{\Tr}{Tr}
\DeclareMathOperator{\End}{End}

\DeclareMathOperator{\GL}{GL}
\DeclareMathOperator{\SL}{SL}
\DeclareMathOperator{\Mat}{Mat}
\DeclareMathOperator{\cl}{cl}
\newcommand{\one}{\mathbf 1}

\newcommand{\OO}{\mathrm O}
\newcommand{\zar}[1]{\overline{#1}^{\,\rm Zar}}
\renewcommand{\ggg}{\mathbf G}
\newcommand{\mh}{\mathscr M}
\DeclareMathOperator{\Lie}{Lie}

%% file: sec/0_abstract.tex
\begin{abstract}
We prove a complexity dichotomy for Holant with complex algebraic weights on every finite domain. Choose two disjoint sets of free ends of a gadget. We compare the ranks of the signature matrices indexed by each set and by their union.

If the joint rank can drop in a limit with both separate ranks fixed, evaluation is $\sharpP$-hard on covers of one graph. Otherwise we split the edge spaces into blocks, evaluate fixed blocks by cycle traces and quadratic sums, and sum over the block choices in polynomial time.

Four free ends suffice for the test. At fixed domain size, a polynomial-time algorithm finds a smallest failing gadget or certifies that all pass for dense tables over a common number field.
\end{abstract}

%% file: sec/1_intro.tex
\section{Introduction}\label{sec:domain}

In Holant each edge of a graph receives a state. Each vertex assigns a weight to the states on its incident edges. We classify the complexity of summing the resulting products over all edge assignments.

On the Boolean domain \cite{CCbook}, Meng, Wang, Xia and Zheng \cite{MWXZ} proved a dichotomy given a nonzero odd-arity signature. Xia \cite{Xia4} classified the even cases by the binary signatures obtainable by gadgets and the factorizations of quaternary signatures. The $C_2$ case appears in \cite{Zhou}.

Several higher-domain dichotomies concern $\Hol^*$, with all unary signatures free \cite{CLX3,CIreal,CIcomplex,LiSymmetric}. For ordinary Holant we start with a rank condition on a fixed graph and derive a four-end test in Section~\ref{sec:fourport}.

\subsection{Signatures, gadgets and three ranks}\label{sec:rankexample}

Let $D$ have $d$ states and let $\alg$ be the field of complex algebraic numbers. Fix a finite set $\F$ of \emph{signatures} $f:D^k\to\alg$ of various arities $k$. A \emph{signature grid} is a graph $G$ with a signature $f_v\in\F$ of arity $\deg(v)$ at each vertex and an order on its incident ends. Write $x_v$ for their ordered states. The problem $\Hol_D(\F)$ asks for
\[
                 Z(G)=\sum_{x:E(G)\to D}\prod_{v\in V(G)} f_v(x_v).
\]
A loop supplies the same state twice. Parallel edges are allowed. Isolates contribute scalars and vertex-free circles contribute $d$.

A \emph{gadget} or \emph{ordinary diagram} has an ordered boundary $B$ of free ends. Fixing their states and summing over the internal edges gives a signature $f$. For $X\subseteq B$, use $X$ as the row positions and $B\setminus X$ as the column positions of its \emph{signature matrix}. Denote its rank by $r_X(f)$.

For instance, take $D=\{0,1\}$ and $F(a,b,c,e)=\one[a=b]\one[c=e](1+\one[a=c])$. Chain $m$ copies by joining positions $2,4$ to $1,3$ of the next copy. The same pair $(a,c)$ propagates along the chain, with weight $2^m$ if $a=c$ and $1$ otherwise. Divide by $2^m$.

With rows $(a,c)$ and columns $(b,e)$ the signature matrix and its limit are
\[
 \begin{array}{c|cccc}
       &00&01&10&11\\ \hline
  00&1&0&0&0\\
  01&0&2^{-m}&0&0\\
  10&0&0&2^{-m}&0\\
  11&0&0&0&1
 \end{array}
 \qquad\xrightarrow{\ m\to\infty\ }\qquad
 \begin{array}{c|cccc}
       &00&01&10&11\\ \hline
  00&1&0&0&0\\
  01&0&0&0&0\\
  10&0&0&0&0\\
  11&0&0&0&1
 \end{array}
\]
The joint rank drops from $4$ to $2$. For $a$ alone the rows have disjoint supports since $b=a$. Both survive, witnessed by $0000$ and $1111$. The same holds for $c$, so both separate ranks stay two.

\subsection{The rank condition and the dichotomy}\label{sec:wholest}

Fix a connected signature grid $H$, the \emph{base}. Its $n$-sheeted \emph{covers} have $n$ copies of each vertex. Each edge independently matches the copies at its two ends by a permutation.

Joining two ends uses $u^\T v$ on $V=\C^d$. Apply $C_e\in\GL_d$ and $C_e^{-\T}$ to the two ends of each edge $e$. These holographic transformations preserve all cover values since $(C_e u)^\T(C_e^{-\T}v)=u^\T v$. They preserve ranks by invertible row and column operations.

In the closure of this orbit choose a tuple minimizing the sum of the squared moduli of all entries. This \emph{balanced} tuple is unique up to paired unitary changes \cite{KN} and has the same cover values by continuity.

Mark the ends of each edge $e$ by $V_e$ and $V_e^\vee$. Use copies of the balanced signatures, joining only opposite ends of the same edge type. Allow bare wires and disjoint unions. For boundary $B$ let $\mathscr C_H(B)$ be the common zero set of all homogeneous polynomials vanishing on these outputs. This is the Zariski closure of their scalar multiples in the original $d$ coordinates.

\begin{definition}[Rank condition]\label{def:whole}
A base $H$ passes if, for every boundary $B$, disjoint $X,Y\subseteq B$ and convergent sequence $f_j\to f\ne0$ in $\mathscr C_H(B)$,
\[
       \left.\begin{aligned}
       r_X(f_j)&=r_X(f)\\
       r_Y(f_j)&=r_Y(f)
       \end{aligned}\right\}\ \text{for all } j
       \quad\Longrightarrow\quad
       r_{X\cup Y}(f_j)=r_{X\cup Y}(f)\ \text{for all large }j .
\]
The set $\F$ passes if every connected base over $\F$ passes.
\end{definition}

If the minimum is zero, only bare wires contribute and the base passes.

\begin{theorem}[Main theorem]\label{th:whole}
For every nonempty finite domain $D$ and every fixed finite set $\F$ of complex algebraic signatures, $\Hol_D(\F)$ is in $\FP$ if the rank condition holds. If it fails, evaluation is $\sharpP$-hard even on covers of one fixed connected graph.
\end{theorem}

Here $\FP$ means polynomial-time exact evaluation in the number field of the signature alphabet $\F$. Hardness uses polynomial-time Turing reductions.

For the chain above take one vertex $F$ with loops joining $1,2$ and $3,4$. Since $F$ is real and symmetric in the ends of each loop, opposite marginals agree. Thus $F$ is balanced (Section~\ref{sec:methods}). The chain respects the two edge types and proves hardness. On $d\ge2$ states it gives $(d,d,d^2)\to(d,d,d)$.

Four-ary equality gives $d$ choices per component \cite[Theorem~3.3]{CompanionFramework}. The two problems have the same binary directions. In either, equalities pair the two free ends and colour symmetry forces a scalar diagonal. The difference appears at four ends. Joining occurrences of each variable cyclically realizes counting CSP with weight $1+\one[a=c]$ from $F$, also proving hardness by Theorem~\ref{th:cc}.

Section~\ref{sec:hard} proves hardness on covers. Otherwise Section~\ref{sec:structure} evaluates fixed blocks of the edge spaces, Section~\ref{sec:wholeproof} recovers them modulo primes, and Section~\ref{sec:sumproof} sums over the blocks using the row structure of counting CSP \cite{CC}. This completes the \hyperref[sec:assembly]{proof of the dichotomy}. Section~\ref{sec:fourport} gives the quaternary test and its relation to \cite{CompanionFramework}.

%% file: sec/2_methods.tex
\section{Preliminaries}\label{sec:methods}

We view an arity-$k$ signature as a tensor in $V^{\otimes k}$, $V=\C^d$. State labels may come from $\Fq$ or $\Fq[t]/(p)$ for irreducible $p$. Take $d\ge2$, since one state gives a product. Proportional nonzero signatures have the same \emph{direction}.

\subsection{Marginals of a signature}

Join $f\ne0$ to its complex conjugate outside $X$. For the signature matrix $M_X$ this gives $M_XM_X^*$, with $*$ denoting conjugate transpose. The \emph{marginal} $\rho_X=M_XM_X^*/\|f\|^2$ has image $\im M_X$ and rank $r_X(f)$. A \emph{state} is any positive semidefinite matrix of trace one. Marginalizing takes a partial trace. Write $\supp\rho$ for the image and $\mu(\rho)$ for the least positive eigenvalue.

Balance means the unnormalized marginals at opposite ends agree up to transpose. These stationary equations for Hermitian changes suffice by polar decomposition and convexity along positive one-parameter groups \cite{KN}. Taking traces gives equal vertex norms on a connected base. For positive norm the opposite marginal images are the \emph{active spaces} of Proposition~\ref{prop:rankdrop}.

A nonnegative matrix has \emph{block rank one} if it has rank one on each nontrivial component of its bipartite support graph. For states on $X\otimes Y$ we use the following extension. Call $\rho$ \emph{matched} if on its marginal supports
\begin{equation}\label{eq:kmsform}
 \begin{gathered}
   X=\bigoplus_i A_i\otimes B_i,\qquad
   Y=\bigoplus_i\overline A_i\otimes C_i,\\
   \rho=\bigoplus_i p_i|\sqrt{\eta_i}\rangle\langle\sqrt{\eta_i}|
                         \otimes\beta_i\otimes\gamma_i .
 \end{gathered}
\end{equation}
Both sides choose the same block $i$ with probability $p_i>0$. There they share the vector $|M\rangle=\sum_{a,b}M_{ab}e_a\otimes e_b$ for $M=\sqrt{\eta_i}$. The remaining factors are independent. The states $\eta_i,\beta_i,\gamma_i$ are positive definite.

For diagonal $\rho$ this is block rank one. Indeed contractions on $Y$ commute and span $\bigoplus_i\End(A_i)\otimes\beta_i$, forcing $\dim A_i=1$ and diagonal factors on disjoint supports. Conversely normalize each rank-one rectangle. Block $i$ has least positive eigenvalue $p_i\mu(\beta_i)\mu(\gamma_i)$, whereas the two marginal minima are at most $p_i\mu(\beta_i)$ and $p_i\mu(\gamma_i)$. Hence
\begin{equation}\label{eq:matchedgap}
        \mu(\rho)\ge\mu(\Tr_Y\rho)\,\mu(\Tr_X\rho).
\end{equation}
If the separate ranks persist at a nonzero limit, the right side stays bounded away from zero, preserving the joint rank.

\subsection{Diagrams and changes of basis}\label{sec:identities}

Let $W$ be the direct sum of the label spaces, $z\in W$ the tuple of signatures, and $U$ the boundary tensor space. Use $G=\OO_d$ for equality wires or $G=\prod_e\GL(V_e)$ acting dually at opposite directed ends \cite{Young25,CY26}.

\begin{theorem}[Diagrams and orbits {\cite[Lemma~4.1 and Theorems~4.13--4.14]{CompanionFramework}}]\label{th:fixer}
\textup{(i)} The diagram span at $z$ consists of the values $P(z)$ of equivariant polynomial maps $W\to U$. \textup{(ii)} Two tuples agree on every closed diagram exactly when their orbit closures meet. \textup{(iii)} If $Gz$ is closed, the span is $U^{G_z}$, the fixed space of the stabilizer.
\end{theorem}
\begin{proof}
Internal changes cancel. Conversely polarize the labels. The first fundamental theorem \cite{Weyl} spans the invariant tensor by pairings respecting types and duality, precisely the allowed wirings.

To extend an equivariant regular map from a closed invariant subset, extend its coordinates and average $gP(g^{-1}x)$ over a Zariski dense maximal compact subgroup.

Diagrams are constant on orbit closures. On disjoint closures extend zero and one and apply (i) with empty boundary. For (iii) extend $gz\mapsto gu$ on $Gz\simeq G/G_z$ for $u\in U^{G_z}$ \cite{BorelGroups}. Equivariance gives the converse.
\end{proof}

The extension works also for products of special linear groups. At minimum norm the orbit is closed and $G_z$ is adjoint-stable \cite{KN}, so it fixes the dual $z^*$. Hence $P(z)=z^*$ for some equivariant $P$, with algebraic coefficients at algebraic $z$ by linear equations.

For a uniform spanning list compute multihomogeneous generators of $\C[W\oplus U^\vee]^G$ \cite{DKalgo}. A monomial linear in the dual variable uses one generator linear there and scalar factors. List the wirings in the label degrees of these linear generators.

To test a homogeneous equation of degree $r$, group $r$ copies of each wire. Independent summation gives $C(z^{\boxtimes r})=C(z)^{\otimes r}$ for every diagram $C$. The equation is now linear, so test a spanning list.

\subsection{Interpolation by words}\label{sec:words}\label{sec:binary}

A \emph{transfer} has $t$ inputs and $t$ outputs. Series composition is matrix multiplication. With $n=d^t$, Zariski closure $\cl$ and $\mathscr U_t$ the monoid of invertible ordinary transfers, put
\[
   \widetilde G_t=\cl_{\GL_n}\langle \C^\times I,\mathscr U_t\rangle,
   \qquad \ggg_t=\widetilde G_t/\C^\times I,\qquad
   \mh_t=\cl_{\Mat_n}\widetilde G_t .
\]

\begin{lemma}[Products of powers {\cite[Lemma~4.5]{CompanionFramework}}]\label{lem:wordfamilies}
For a monoid $S\subseteq\GL_n(K_0)$ over a finitely generated subfield $K_0\subset\C$ the closure in $\GL_n$ is a group. A finite union of families $B A_1^{u_1}\cdots A_l^{u_l}$, with $B,A_i\in S$, $l\le n^2$ and $u_i\ge1$, is dense in it. The eigenvalues of each $A_i$ generate a torsion-free group.
\end{lemma}
\begin{proof}
By Jordan form, a regular function on $A^j$ has the form $\sum_\lambda p_\lambda(j)\lambda^j$ with distinct nonzero bases. If $E$ shifts $j$ by one, $E-\lambda$ lowers degree on the $\lambda$-term and is invertible on all other terms of bounded degree. Applying enough shifts to kill all but one term shows that a sum vanishing for $j\ge1$ vanishes for every integer $j$. Taking $j=-1$ gives $A^{-1}$ in the closure. Hence $G=\cl_{\GL_n}S$ is a group.

For a transcendence basis $t$ of $K_0/\Q$, all roots of unity in the splitting field of the characteristic polynomial of any $A\in S$ have degree at most $n![K_0:\Q(t)]$ over $\Q$. Take a common multiple $e$ of their possible orders. The eigenvalues of $A^e$ generate a free abelian group. Order its elements lexicographically in a basis. Two nonzero sums as above have nonzero product, since the largest base in the product occurs just once and its coefficient is a product of nonzero polynomials. Thus the closure of the positive powers of $A^e$ is irreducible.

Starting with $\{I\}$, append such closures and close the product whenever it grows. Each contains $I$, so every step raises dimension. After at most $n^2$ steps the result lies in $G^\circ$ and contains every $e$th power in $G$ by density. It equals $G^\circ$ since the power map has differential $eI$ at $I$. Translate by one point of $S$ in each component.
\end{proof}

\begin{theorem}[Computing the invertible action {\cite[Theorem~4.6]{CompanionFramework}}]\label{th:unit}
For algebraic signatures one can compute equations over $\alg$ for $\widetilde G_t,\mh_t$, find generators up to closure and scalars, and decide whether all ordinary transfers lie in $\mh_t$. The invertible directions form a finite group exactly when $\dim\ggg_t=0$. Otherwise some ordinary direction has infinite order.
\end{theorem}
\begin{proof}
Enumerate ordinary invertibles and include $2I$ for scalars. Compute each group closure \cite{DJK} and eliminate the inverse determinant to get homogeneous equations for its matrix closure. Test each equation $P$ on invertibles by testing $(\det)P$ on all transfers (Section~\ref{sec:identities}). Success certifies equality and Lemma~\ref{lem:wordfamilies} guarantees termination. Drop the determinant to test all transfers.

If every direction has finite order, each $A_i$ is diagonalizable with torsion eigenvalue ratios, hence scalar by torsion-freeness. Only finitely many $[B]$ remain. A finite submonoid is a group, and finiteness is equivalent to dimension zero.
\end{proof}

\begin{theorem}[Simultaneous substitution {\cite[Theorem~4.7]{CompanionFramework}}]\label{th:wordspan}
One can adjoin a fixed finite list of algebraic points of $\mh_t$ by polynomial-time Turing reduction. For $r$ occurrences of one target, at most $\binom{n^2+r-1}{r}$ queries suffice. The same bound holds for the closed scalar cone of nonempty words in a fixed finite transfer list, allowing singular generators and querying the list.
\end{theorem}
\begin{proof}
Inserting the same $W$ at all $r$ sites gives a homogeneous polynomial of degree $r$. Let $v_r(W)$ list the degree-$r$ monomials in the entries. The only identity needed for a query is
\[
 v_r(T)=\sum_i c_i v_r(W_i)
 \quad\Longrightarrow\quad
 Z(G[T])=\sum_i c_i Z(G[W_i]).
\]
Read words in order of length in the generators of Theorem~\ref{th:unit} or the given list. Start at the identity, or at the letters for nonempty words. Retain each word whose vector increases the span. Left multiplication acts linearly on the monomials, so extending only retained words spans all lengths. By homogeneity the span contains the vectors of the closed scalar cone. Its dimension bounds both the query count and the length of each retained word. Elimination has polynomial bit cost over a fixed number field. Repeat for each target.

For invertible letters, $O(r^{n-1})$ length suffices. All powers of any one matrix lie in a space of dimension at most $n$ by Cayley--Hamilton. Their $r$th tensor powers span at most $\binom{n+r-1}r$ dimensions, and the first dependence persists by multiplication. Truncate each exponent in Lemma~\ref{lem:wordfamilies} at this bound. Density gives the same span since the entries of $W^{\otimes r}$ are the monomials above.
\end{proof}

For singular $T$ large powers kill the zero primary part. Each identity on $T^j$ vanishes separately at every nonzero base by the shift argument in Lemma~\ref{lem:wordfamilies}. Set $j=0$ in its polynomial coefficients and substitute a character $\chi(\lambda)$ for $\lambda^j$. This respects coincident products, so $\sum_{\lambda\ne0}\chi(\lambda)P_\lambda$ lies in the power closure for primary projections $P_\lambda$. This includes real powers on positive supports. In joint conjugate identities take $\chi$ respecting conjugation.

\subsection{Classical registers}

A \emph{classical register} is an orthonormal list with equality signatures of all positive arities, including unary summation and the required dual orientations. A controlled table keeps the register labels as free indices.

\begin{theorem}[Nonnegative matrices, Cai and Chen {\cite[Lemma~3]{CC}}]\label{th:cc}
For a fixed nonnegative algebraic matrix $M$ failing block rank one, counting CSP with weight $M$ is $\sharpP$-hard even on bipartite instances with row variables on the left. This includes tuple indices on classical registers with copying.
\end{theorem}
\begin{proof}
Subdividing edges realizes $MM^\T$. Each nonzero component stays connected with positive diagonal and unchanged rank. Apply \cite[Theorem~2 and proof of Lemma~3]{CC}. Copy tuples coordinatewise.
\end{proof}

%% file: sec/3_channels.tex
\section{From a rank drop to hardness}\label{sec:hard}

Send a matrix from one set of free ends to another and back. For matched marginals this round trip is a projection. Otherwise iterating it gives both a rank drop and a hard family of covers.

\subsection{A projection test}\label{sec:kms}

For a state $\rho$ on $X\otimes Y$ restrict to the supports of $\sigma=\Tr_Y\rho$ and $\tau=(\Tr_X\rho)^\T$ on $X,\bar Y$. With $\Gamma_D(B)=D^{1/2}BD^{1/2}$ and $*$ the Hilbert--Schmidt adjoint, set
\begin{equation}\label{eq:kmschannel}
 T(B)=\Tr_Y\bigl(\rho(I\otimes B^\T)\bigr),\qquad
 \Phi=\Gamma_\sigma^{-1}T,\qquad \Psi=\Gamma_\tau^{-1}T^*,\qquad S=\Phi\Psi .
\end{equation}

\begin{theorem}[A weighted marginal test]\label{th:kms}
On the marginal supports,
\[
 \rho\text{ has form \eqref{eq:kmsform}}
       \quad\Longleftrightarrow\quad S^2=S
       \quad\Longleftrightarrow\quad \tr S=\tr(S^2).
\]
For every $\rho$, $S^j$ converges to a projection onto the fixed algebra $\A(X:Y)=\bigoplus_i\End(A_i)\otimes I_{B_i}$. From $\rho$ and its adjoint in the cone one can construct the orthogonal projection onto this algebra and copies of its block index, also for unequal block sizes and with classical controls. Jointly available algebraic inputs up to scale give simultaneous interpolation.
\end{theorem}
\begin{proof}
Reshaping a pure-state decomposition gives $T(B)=\sum_j U_jBU_j^*$. Thus $\Phi,\Psi$ are unital completely positive and adjoint for $\tr(B^*\Gamma_D(C))$ with the respective marginal weights. Hence $S$ is positive self-adjoint in this metric and contractive in operator norm by Schwarz. Its eigenvalues lie in $[0,1]$, so $S^j$ converges and $\tr(S-S^2)=\sum_\lambda\lambda(1-\lambda)$ vanishes exactly for a projection.

For either map $L$, Schwarz gives $Q(B)=L(B^*B)-L(B)^*L(B)\ge0$ \cite{ChoiSchwarz}. By $\tr(\sigma\Phi(B))=\tr(\tau B)$ and its converse for $\Psi$, the marginal trace of $Q(B)$ is the loss in $\tr(DB^*B)$. At a fixed point both losses vanish. Thus $Q(B)=0$ by faithfulness. The linear term of $Q(B+tC)$ vanishes in every complex direction, giving $L(B^*C)=L(B)^*L(C)$. Using $B^*$ too gives multiplication on both sides. The maps therefore identify the two fixed algebras.

The limit $E$ commutes with left and right multiplication by the fixed algebra. It kills cross terms and averages each multiplicity against a state. In corresponding matrix units state preservation gives $\sigma_i=p_i\eta_i\otimes\beta_i$ and $\tau_i=p_i\eta_i\otimes\gamma_i^\T$ with faithful factors. If $S^2=S$, then $\im\Phi=\im S$ by adjointness. Thus $\Phi=\Phi(\Psi\Phi)$ averages against $\gamma_i^\T$ and identifies matrix units. Substitution in $\rho=\sum T(E_{uv})\otimes E_{uv}$ gives \eqref{eq:kmsform}. Conversely this form gives $S=E$.

To copy the block index let $E_0$ project onto $\im E$, the support of $EE^*$. Put $\mathcal R(L)=\sum L(E_{uv})\otimes E_{vu}$. On block $(i,i)$, $\mathcal R(E_0)$ is the swap of the $A_i$ factors divided by $\dim B_i$. It vanishes elsewhere. For block projections $P_i$ its square has support projection $Q=\sum_i P_i\otimes P_i$, also obtained by rearranging the projection onto $\Span\{P_i\}$ and taking support. Chaining adjacent tests gives $\sum_i P_i^{\otimes h}$, with $I$ for $h=1$. Normalize each label by $(\Tr_2 Q)^{-1/2}$ and undo by its inverse. Copy earlier controls to both sides and recover them by normalized traces of the restored projections. Theorem~\ref{th:wordspan} supplies the powers and limits in reverse substitution order.
\end{proof}

%% file: sec/3_criterion.tex
\subsection{A rank drop in a chain}\label{sec:ordinaryidentity}

To form $S$ we need adjoints. Let $\rho_{f,a}$ be the normalized marginal at end $a$ of $f$, transposed at a dual end. Suppose positive weights satisfy
\begin{equation}\label{eq:measurebalance}
   \sum_{f,a:\,V_e} w_f\,\delta_{\rho_{f,a}}
     =\sum_{f,a:\,V_e^*} w_f\,\delta_{\rho_{f,a}}\qquad\text{for each type }e .
\end{equation}
A balanced graph satisfies this with unit weights after dropping zero signatures.

\begin{lemma}[Adjoints from balance {\cite[Lemma~6.4]{CompanionFramework}}]\label{lem:balancedpowers}
Under \eqref{eq:measurebalance} the scalar-saturated Zariski closures of ordinary diagrams are adjoint-closed at every directed boundary.
\end{lemma}
\begin{proof}
Normalize the labels and take $\sqrt{w_f}\,f^{\boxtimes m}$. Equation~\eqref{eq:measurebalance} equates the opposite sums of $w_f\rho_{f,a}^{\otimes m}$, so the enlarged tuple is minimal. By Theorem~\ref{th:fixer}(iii) its adjoints lie in the diagram spans. Each wiring gives a scalar times $g^{\otimes m}$ for an original diagram $g$. Hence every homogeneous identity of degree $m$ on the $g$ holds on the corresponding adjoints. Vary $m$, substitute and take closures.
\end{proof}

For a diagram $f$ of signatures and adjoints, split its ends into $X,Y,Z$, allowing empty sets. Set $R=\Tr_X(ff^*)$, $P=\Tr_Z R$ and $Q=\Tr_Y R$. The \emph{ordinary test} requires, for every such ordered split,
\begin{equation}\label{eq:ordinaryidentity}
             (P\otimes I)R(I\otimes Q)=(I\otimes Q)R(P\otimes I).
\end{equation}

\begin{lemma}[A marginal bound]\label{lem:ordinaryidentity}
A matched $R$ satisfies \eqref{eq:ordinaryidentity}. For any unit vector satisfying the identity, $\mu(Q)\ge\mu(\rho_X)\mu(P)$.
\end{lemma}
\begin{proof}
On supports the identity says that $R$ commutes with $P\otimes Q^{-1}$. In \eqref{eq:kmsform} this follows since $\eta\otimes(\eta^\T)^{-1}$ fixes $|\sqrt\eta\rangle$.

Since $\Tr_Y R=Q$, choose a common unit eigenvector $u$ with $Ru=\lambda u$, $\lambda>0$, meeting the least positive eigenspace of $Q$. Its eigenvalue $a$ for $P\otimes Q^{-1}$ is at least $\mu(P)/\mu(Q)$, and $\lambda\ge\mu(\rho_X)$ by Schmidt decomposition. Set $w=\sqrt\lambda(I\otimes Q^{-1/2})u$. Since $\lambda uu^*\le R$, the $Z$ marginal of $ww^*$ is at most $I$. So is the $Y$ marginal by Schmidt decomposition. Hence $\lambda a=\tr(P\,\Tr_Z ww^*)\le\tr P=1$.
\end{proof}

\begin{lemma}[Rank loss on a bundle]\label{lem:bundleloss}
In a system closed under tensor products, contraction, permutation, adjoints, scaling and rational powers on positive supports, an unmatched positive matrix gives a sequence violating Definition~\ref{def:whole}. All sufficiently late terms violate \eqref{eq:ordinaryidentity}.
\end{lemma}
\begin{proof}
Form $S$ on the first support $U$ by Theorem~\ref{th:kms}, extending by zero. Chain $j$ copies. On the first two positions of $D_j=\mathcal R(S^j)$ the joint rank is $\rank S^j$. It stays fixed for $j\ge1$ and drops at the limit since $S$ has eigenvalues $1$ and some $\lambda\in(0,1)$.

Joining the last two positions gives
\[
\begin{tikzpicture}[baseline=-.6ex,x=1cm,y=1cm,line width=.55pt]
 \draw (0,.18) node[left]{$a$} -- (1.35,.18) (0,-.18) node[left]{$b$} -- (1.35,-.18);
 \draw (1.88,.18) -- (3.13,.18) arc(90:-90:.18) -- (1.88,-.18);
 \node at (1.62,0) {$\cdots$};
 \foreach \x in {.7,2.48} \node[draw,fill=white,inner sep=3pt,minimum height=7mm] at (\x,0) {$S$};
\end{tikzpicture}
 \quad=\quad \sum_c D_j(a,b,c,c)=(S^j(I_U))_{ab}=\delta_{ab}.
\]
Both separate ranks stay $\dim U$ through the limit. Normalize $D_j$ and take the split $1\,|\,2\,|\,34$. The first two marginal minima stay bounded away from zero. The third tends to zero by Schmidt decomposition, contradicting Lemma~\ref{lem:ordinaryidentity}.
\end{proof}

\phantomsection\label{sec:ordinaryoperations}
Allow contractions, scalings, Euclidean limits and rational powers on positive supports, with exponent zero giving the support projection.

\begin{lemma}[Stability under contraction and powers]\label{lem:ordinaryoperations}
If the ordinary test passes, every nonzero positive operator so obtained on two bundles is matched after normalization. Every resulting nonnegative matrix on classical indices has block rank one. Both hold at specified common values of earlier classical indices.
\end{lemma}
\begin{proof}
The identity persists by homogeneity, continuity and multiplicative substitution on real eigenvalues, treating power labels successively. For $cM\ge0$ use $(cM)^t=|c|^t(M^*M)^{t/2}$. Apply Lemma~\ref{lem:bundleloss}. To fix an index, copy it to all three bundles. The identity then holds on each slice. Copying both indices of a classical table makes it diagonal, so Section~\ref{sec:methods} applies.
\end{proof}

\phantomsection\label{sec:ordinarycone}
To pass to Zariski closure we separate the arguments $f,\bar f$ in \eqref{eq:ordinaryidentity}.

\begin{lemma}[Closure of the ordinary test]\label{lem:ordinarycone}
For a finite directed alphabet containing adjoints up to scale, the ordinary test persists on the scalar-saturated Zariski closures at all boundaries. In particular every nonzero positive matrix there is matched after normalization.
\end{lemma}
\begin{proof}
Purify the matched $XY$ marginal of a nonzero diagram $f$ on $Z$ by Lemma~\ref{lem:ordinaryoperations}. Each orthogonal block $i$ is a product of three pure pairs of dimensions $a_i,b_i,c_i$ on $XY,XZ,YZ$. Apply the inverse square root of the $X$ marginal. In Schmidt bases the first two pairs become identities and the third a unit pair $C_i$. The new $Y$ marginal is $b_i I_{a_i}\otimes C_iC_i^*$. Its inverse square root leaves three identities times $b_i^{-1/2}$.

Partition by dimensions and into finitely many small neighborhoods of the bases. Contract normalized $f,g^*$ in one neighborhood along $X$. Write $J_{f,i}$ for the $X$ block isometries. The rank across the two $Y$ legs is $\sum_{i,j}c_ic_j r_{ij}$, where $r_{ij}$ is the tensor rank of $J_{f,i}^*J_{g,j}$ across the $a,b$ factors. Indeed the identity pairs transmit this overlap, the untouched pairs contribute $c_ic_j$, and different block pairs have disjoint rows and columns. At equal bases the rank is $\sum_i c_i^2$ with full individual supports. By \eqref{eq:matchedgap} it stays constant nearby, uniformly by compactness. Diagonal overlaps remain invertible, forcing $r_{ij}=\delta_{ij}$. Repeat for the other bundles.

Extend each frame of $f$ by a basis of the kernel of the adjoint frame of $g$. The factored overlaps put $f,g^*$ in dual coordinates with common blocks and independent pair parameters. For conjugate parameters \eqref{eq:ordinaryidentity} holds by Lemma~\ref{lem:ordinaryidentity}. Such pairs are Zariski dense, so the identity holds for all parameters. Take closure in each argument, then set $g=f$. Closure respects finite unions. The cones admit adjoints, contractions and support powers, so Lemma~\ref{lem:bundleloss} applies.
\end{proof}

\begin{prop}[The rank condition and matched marginals]\label{prop:rankdrop}
A nonzero balanced base passes exactly when every nonzero positive semidefinite matrix in $\mathscr C_H$ on two bundles of active wires is matched after normalization. Passing is invariant under field automorphisms of $\C$.
\end{prop}
\begin{proof}
On active wires the cones admit adjoints by Lemma~\ref{lem:balancedpowers} and support powers by Section~\ref{sec:words}. Joining $f$ to $f^*$ off $X\cup Y$ gives the joint marginal up to scale. Matching prevents rank loss by \eqref{eq:matchedgap}. Lemma~\ref{lem:bundleloss} proves the converse.

The active identity extends by zero to a marginal support projection. Full diagrams add only bare wires to zero-extended active diagrams. Pass to a subsequence with one wiring pattern, multiplying cut ranks by fixed positive integers.

For a fixed split let $S_{a,b,c}$ consist of outputs in the full cone of ranks $a,b,c$ on $X,Y,X\cup Y$. The condition reads
\begin{equation}\label{eq:rankdrop}
             \zar{S_{a,b,c}}\cap S_{a,b,c'}=\varnothing\qquad(0<c'<c).
\end{equation}
Euclidean and Zariski closures agree for constructible sets. Field automorphisms transport the closed orbit, the cones and the defining minors.
\end{proof}

\begin{cor}[The test on a fixed base]\label{cor:weakstrong}
A base passes exactly when the ordinary test holds on its minimum-norm representative with adjoints. For arbitrary complex input tables on this base, this defines a real semialgebraic set over the real algebraic numbers.
\end{cor}
\begin{proof}
Apply Proposition~\ref{prop:rankdrop}. Lemmas~\ref{lem:balancedpowers} and~\ref{lem:ordinaryidentity} give necessity, Lemma~\ref{lem:ordinarycone} sufficiency. The identities generate a finitely generated real polynomial ideal. Arbitrary approximation describes orbit closure by constructibility. Impose balance there and project by real quantifier elimination, which also selects algebraic minima.
\end{proof}

\begin{lemma}[Balancing]\label{lem:ordinarybalance}
If a tuple on a directed base passes the ordinary test with adjoints, so does every minimum-norm tuple in its paired orbit closure.
\end{lemma}
\begin{proof}
Minimize norm on the nonempty closed set of passing tuples in the orbit closure. Let $B,C$ be opposite unnormalized marginals, transposing the dual one. For the support projection $P$ of $B$ apply $P+t^{-1}(I-P)$ and its inverse transpose. As $t\to0$ only the opposite end is compressed by $P^\T$, also on loops. This preserves the test by Lemma~\ref{lem:ordinaryoperations}. Minimality gives $\im C\subseteq\im B$, hence equality by symmetry.

On this support paired $B^t$ preserves the test for rational $t$ of either sign. Differentiation gives $\tr((B-C)\log B)=0$, and likewise for $C$. Subtract in eigenbases to get
\[
       0=\sum_{i,j}|\langle u_i,v_j\rangle|^2
                    (b_i-c_j)(\log b_i-\log c_j).
\]
Only equal eigenvalues overlap. Thus $B=C$ on every edge, and paired unitary equivalence gives the result.
\end{proof}

%% file: sec/3_hardness.tex
\subsection{Hardness from two interacting wires}\label{sec:liemix}

Allow algebraic signatures with adjoints up to scale, wiring, algebraic scalings and Theorem~\ref{th:wordspan}. On $a$ copies of a wire $W$, let $\mathfrak g_a=\Lie\widetilde G_a$ be the tangent space at $I$ and $\mathfrak l_a$ the sums of single-wire operators.

\begin{theorem}[Locality or hardness]\label{th:liemix}
The following are equivalent.
\begin{enumerate}
\item $\mathfrak g_2\subseteq\mathfrak l_2$.
\item $\mathfrak g_a\subseteq\mathfrak l_a$ at every width $a$.
\item For every $A\in\widetilde G_a$ at every width, $A^*A$ is a product of single-wire positive definite matrices.
\end{enumerate}
Failure gives $\sharpP$-hardness. Condition \textup{(i)} is decidable. The result applies also to the image of a fixed algebraic orthogonal projection on a bundle, treated as one directed wire, when the projection, the given finite transfer list and their adjoints are jointly available for interpolation.
\end{theorem}
\begin{proof}
Real powers give $\log(A^*A)\in\mathfrak g_a$. Under (ii), exponentiating commuting single-wire terms gives (iii). Conversely differentiate (iii) on $\exp(2tH)$ for Hermitian $H\in\mathfrak g_a$. Products have tangent space $\mathfrak l_a$ at $I$, and Hermitian elements span by adjoint closure.

Normalized partial trace preserves the Lie algebras by density of scaled ordinary transfers and invertibility near $I$. Reinserting $I$ projects onto the scalar part. Subtraction gives the traceless part. Thus (ii) fails exactly when $L_a=\mathfrak g_a\cap\mathfrak{sl}(W)^{\otimes a}$ is nonzero for some $a\ge2$.

Contracting two such tensors over shared positions, leaving each a free position, stays in the corresponding $L$. Indeed trace the shared factors in $e^{sA}e^{tB}$. Tracelessness kills both first derivatives, so the mixed derivative satisfies the linearized group equations. In a trace-orthonormal Hermitian basis this gives multiplication in $L_2$ and $MM^*\in L_2$ for every one-position flattening $M$ of a tensor in $L_a$. Thus (i) implies (ii).

Suppose (i) fails. Let $U$ span the column spaces of all such $M$. A finite sum of $MM^*$ has image $U$. Its support projection belongs to $L_2$ by polynomial calculus. In a Hermitian orthonormal basis of $U$ it reads
\begin{equation}\label{eq:liemixcasimir}
                         C=\sum_i H_i\otimes H_i .
\end{equation}
The bracket $[C_{12},C_{23}]=\sum_{i,j}H_i\otimes[H_i,H_j]\otimes H_j\in L_3$ shows $U$ is a Lie algebra, the complexification of its compact skew-Hermitian part. The middle Gram matrix
\begin{equation}\label{eq:liemixgram}
              F=\sum_{i,j}|[H_i,H_j]\rangle\langle[H_i,H_j]|
\end{equation}
has image $[U,U]$. Subtracting its support projection from $C$ gives the projection onto the center.

If the center is nonzero, write its projection as in \eqref{eq:liemixcasimir}. Simultaneously diagonalize the commuting $H_i$ and let $z_u$ list their eigenvalues at $u$. Exponentiating gives a diagonal transfer with weights $W_{uv}=\exp(z_u\cdot z_v)$. Tracelessness gives $z_u\ne z_v$ for some pair, so
\[
          W_{uu}W_{vv}/(W_{uv}W_{vu})=\exp(\|z_u-z_v\|^2)>1 .
\]
Membership in $\widetilde G_2$, diagonality in some $B\otimes B$, positivity of the weights and the strict inequality are real polynomial conditions over $\alg$ by Theorem~\ref{th:unit}. Choose an algebraic solution \cite{BasuReal} and apply Theorem~\ref{th:wordspan}. Join successive occurrences of each variable in a circuit. The basis changes cancel and each circuit carries one state, realizing the hard CSP of Theorem~\ref{th:cc}.

If the center is zero, fix a simple ideal $\mathfrak h$ of $U$. We will realize the identity plus a swap. Slice tensors in $\mathfrak g_{2+b}$ by arbitrary linear functionals on the $b$ auxiliary wires. The span is a Lie algebra since two slices can use disjoint auxiliaries. It contains $U\otimes I,I\otimes U,C$, with doubly traceless parts in $U\otimes U$. Bracketing $C$ with $\mathfrak h\otimes I$ gives a nonzero part of $\mathfrak h\otimes\mathfrak h$. Independent adjoint actions generate the entire product by simplicity and Burnside \cite[Theorem~2.5(i)]{DensityThm}. For $X,Y,Z\in\mathfrak h$ with $[Y,Z]\ne0$,
\begin{equation}\label{eq:liemixdouble}
 [X\otimes Y,X\otimes Z]=X^2\otimes[Y,Z]
       \quad\Longrightarrow\quad X^2-\frac{\tr X^2}{d}I\in U .
\end{equation}
Polarization and commutators put all products in $\C I+U$. They commute with the other ideals, so each $\C I+\mathfrak h$ is an adjoint-closed matrix algebra with scalar center. These algebras act on separate factors of $W$.

For traceless $X$ in a factor of dimension $n$ and multiplicity $l=d/n$, matrix units give
\[
       F(X)=\frac1l\sum_{a,b}[E_{ab},[E_{ba},X]]=\frac{2n}{l}X .
\]
Interpolation isolates the $h$ factors of one size. Their trace tensors are $(S_\nu-I/n)/l$ by matrix units, where $S_\nu$ swaps that factor. Thus $\sum_\nu S_\nu\in\mathfrak g_2$. Exponentiate, scale by $e^{-ht}$ and let $t\to\infty$ to get $\prod_\nu(I+S_\nu)$ up to scale. The Lie bases, projections and limit can be algebraic, so Theorem~\ref{th:wordspan} applies.

Draw each vertex of a plane graph as an oriented disc. At every edge $I+S$ either leaves its facing strands separate or attaches a band. For chosen bands $A$, a spanning forest leaves $c(A)$ discs. Each remaining band splits a boundary by planarity. Thus each factor contributes
\[
      \sum_{A\subseteq E(G)}n^{2c(A)-|V(G)|+|A|}
                           =n^{c(E(G))}T_G(n+1,n+1).
\]
Divide out $(d/n^h)^{|V(G)|}$ from unused factors and take the positive $h$th root. Vertigan \cite{VertiganPlanar} gives hardness. Theorem~\ref{th:unit} gives the tangent test. On a projected wire the same proof applies since paired bases of the image cancel at internal joins.
\end{proof}

%% file: sec/3_covers.tex
\subsection{Realizing the reduction on covers}\label{sec:balancecone}\label{sec:rankcone}

Each edge of the connected base forces the same number of copies of its endpoints in a closed directed diagram. Thus every query on the active balanced tuple is a cover of the original base up to known circle factors.

Write $\mathscr C$ for its cones and $\mathscr D$ for the algebraic signatures obtained by wiring, scaling and word interpolation. Polynomial substitution gives $\mathscr D\subseteq\mathscr C$. Reversing the interpolations makes any fixed finite list in $\mathscr D$ jointly available. Lemma~\ref{lem:balancedpowers} gives adjoints in $\mathscr C$.

Invertibility is open, so Lemma~\ref{lem:wordfamilies} and Theorem~\ref{th:wordspan} supply all algebraic invertible returns in $\mathscr C$. For $A\in\mathscr D$ we may also interpolate maps over a common number field acting invertibly on $\im A$. Place each word after $A$.

\begin{lemma}[Prescribed rank]\label{lem:rankcone}
Let $P\in\mathscr C$ be an algebraic idempotent on $X$, with $U=\im P$ of dimension $r>0$. Then $P$ lies in the Zariski closure of the rank-$r$ maps $A\in\mathscr D$ with $PA|_U$ invertible. We can use $U$ as a directed wire with its own compressed cones. These admit adjoints for orthogonal $P$, and all algebraic invertible returns on products of such wires are available.
\end{lemma}
\begin{proof}
Choose $A\in\mathscr D$ of minimum rank $s$ with $PA|_U$ invertible, starting with $I$. Whenever $PANA|_U$ is invertible for ordinary $N$, minimality gives $\rank ANA=s$. Thus $AN$ acts invertibly on $\im A$. The same open test passes at $N=P$ since $PAPA|_U=(PA|_U)^2$. Interpolation on $\im A$ after $A$ therefore gives $APA\in\mathscr D$ by density. Its rank is $r$, so $s=r$.

Powers of $PAP$ approach $P$ in Zariski closure. Each factors through $A$ with outer factors in the cone, hence lies in the closure of available maps of rank at most $r$. The open conditions $PA|_U$ invertible and $\rank A^2\ge r$ hold at $A=P$.

For such $A$, powers give the projection $Q$ onto $W=\im A$ along $\ker A$. Set
\[
             i=A|_U(PA|_U)^{-1},\qquad j=PQ,\qquad ji=I_U,\quad ij=Q.
\]
These cone maps give a bijection $D\mapsto iDj$ from $P\mathscr C P$ to $Q\mathscr C Q$, inverse $Z\mapsto jZi$. The latter is closed by $QZQ=Z$ and densely generated by $QNQ$ for ordinary $N$ up to scale. Joins cancel by $ji=I_U$, loops give $\tr Q=r$, and openness supplies invertible returns on products. Orthogonal $P$ preserves adjoints in the abstract coordinates.
\end{proof}

\phantomsection\label{sec:registercone}
Use algebraic registers, bases and controlled projections. Binary equality with dual ends projects onto the register span, so Lemma~\ref{lem:rankcone} applies. Copying, squared moduli and diagonal tables initially belong to $\mathscr C$.

\begin{lemma}[Forcing two wires into the same block]\label{lem:registercone}
Either the original problem is $\sharpP$-hard, or both conclusions hold.
\begin{enumerate}
\item Every nonnegative invertible classical cone matrix with positive diagonal is diagonal.
\item Suppose $X=\bigoplus_i X_i$ is an orthogonal decomposition with projections $P_i$ given as a controlled list in $\mathscr C$ on a classical register. Then $P_\Delta=\sum_i P_i\otimes P_i$ is available on the original wires, as is every algebraic cone operator supported on $\im P_\Delta$ and invertible there.
\end{enumerate}
\end{lemma}
\begin{proof}
On each register let $\sim$ be the equivalence generated by supports in (i). The cones are defined over $\alg$, so real closed field transfer gives algebraic witnesses. Multiply finitely many covering all classes, multiply by the transpose and take a power. Positive diagonals retain all edges, giving a symmetric invertible $W$ supported exactly on $\sim$.

Let a cone projection $P$ select product blocks with full single projections, invariant under replacing labels by equivalent ones. At each position form
\begin{equation}\label{eq:crossleak}
                     b_{ki}(T)=\|P_kTP_i\|_{\mathrm{HS}}^2 .
\end{equation}
At $T=P$ this classical matrix is diagonal with positive diagonal. Nearby in the cone it stays invertible with positive diagonal. Thus $P_kTP_i=0$ unless $k\sim i$, so $T$ commutes with $P$ and acts invertibly on $\im P$. For $\rank T\le\rank P$ this gives $T=PTP$.

The exceptional maps of rank at most $\rank P$ with $T\ne PTP$ or $\det(PT|_{\im P})=0$ form a constructible set in the cone. Its Euclidean and hence Zariski closure misses $P$. By Lemma~\ref{lem:rankcone} an available $T$ passes both tests. Powers give $P$ and interpolation gives all supported invertible returns.

Apply this to the support projection of the diagonal interaction with entries $W_{ij}$, formed by copying. This supplies the interaction itself. A nonsingleton class gives a positive invertible block of size at least two, hence hardness by joining variable occurrences cyclically (Theorem~\ref{th:cc}). Otherwise $\sim$ is equality and we may take $P=P_\Delta$.
\end{proof}

\begin{cor}[Hardness from one unmatched marginal]\label{cor:kmscone}
For algebraic inputs with adjoint-closed cones, an unmatched nonzero positive semidefinite cone matrix on two bundles gives $\sharpP$-hardness.
\end{cor}
\begin{proof}
Choose an algebraic failure of \eqref{eq:kmsform} by real closed field transfer over the finitely many block formats. Restrict to the marginal supports by Lemma~\ref{lem:rankcone}. The map $S$ in Theorem~\ref{th:kms} has an eigenvalue in $(0,1)$. It preserves each $P_i\End(X)P_j$ by bimodularity over the fixed algebra. Denote these restrictions by $S_{ij}$.

Copy the block indices to form $w_{ij}(l)=\tr(S_{ij}^l)$. This matrix is nonnegative by the spectrum, symmetric by adjunction and tends to $\diag((\dim A_i)^2)$. For large $l$ it is invertible with positive diagonal. Any nonzero $S_{ij}$ with $i\ne j$ gives $w_{ij}(l)>0$, hence hardness by Lemma~\ref{lem:registercone}(i).

Otherwise choose $i$ containing the intermediate eigenvalue. Bimodularity gives $S_{ii}=\id_{\End(A_i)}\otimes L$, so
\[
 D_{i,l}=\mathcal R(S_{ii}^{\,l})
    =\operatorname{Swap}_{A_i}\otimes\mathcal R(L^l),
 \qquad \mathcal R(L^l)\longrightarrow I_{B_i}\otimes\beta_i .
\]
For large $l$ the second factor is positive definite. If $D_{i,l}^*D_{i,l}$ were a product, its positive square root would be one too. Tracing out both $A_i$ factors would give $\mathcal R(L^l)=H\otimes K$. Then $L^l(D)=H\tr(KD)$ has rank one, impossible since $L^l$ has two distinct positive eigenvalues.

Lemma~\ref{lem:registercone}(ii) supplies $\bigoplus_j D_{j,l}$ on $P_\Delta$. Theorem~\ref{th:liemix} on block $i$ uses only $I$ and the self-adjoint $D_{i,l}$. For each query $N$ run an extra circle through $P_\Delta$ with every wire, including bare circles. This forces a common block $j$ and gives $\sum_j(\dim X_j)Z_j(N)$ for $X_j=A_j\otimes B_j$.

For each distinguishable $j$ choose $N_j$ with $Z_i(N_j)\ne Z_j(N_j)$. Adjoin $N_j$ disjointly inside the circle and subtract $Z_j(N_j)$ times the original query. This kills term $j$ and scales term $i$ by their nonzero difference. Repeat, divide by these factors and the total dimension of indistinguishable blocks, then undo the interpolations.
\end{proof}

\begin{theorem}[Hardness on covers]\label{cor:balancedcover}
For algebraic signatures a single failure of Definition~\ref{def:whole} gives $\sharpP$-hardness on covers of the failing graph.
\end{theorem}
\begin{proof}
Proposition~\ref{prop:rankdrop} supplies an unmatched positive matrix. Corollary~\ref{cor:kmscone} gives hardness for the closed directed diagrams of the balanced base. Each query is a cover of the original graph up to known circle factors.
\end{proof}

%% file: sec/4_pauli.tex
\section{Evaluation for fixed edge blocks}\label{sec:structure}

For a nonzero balanced base passing Definition~\ref{def:whole}, split each active edge as
\[
             V_e=\bigoplus_{a\in D_e}\bigotimes_j X_{e,a,j}.
\]
Dual bases force the two ends to choose the same block $a$. Call each $X_{e,a,j}$ a \emph{position}. For fixed blocks $c=(a_e)_e$ we evaluate cycles of paired positions by traces and the remaining positions in generalized Pauli bases.

Here \emph{available} means in the Zariski closure of scaled outputs. We may contract and take adjoints by Lemma~\ref{lem:balancedpowers}. Proposition~\ref{prop:rankdrop} gives matching for every available positive matrix.

\subsection{Copying classical labels}
Several blocks can share a control. To test all of them by one trace we must use the same power in every block.

\begin{lemma}[A common power]\label{lem:commontrace}
Let $A_j$ be invertible matrices over a field $K$, and let $D$ be the product of their dimensions. If $D\ne0$ in $K$, some $1\le r\le D$ gives $\tr(A_j^r)\ne0$ for every $j$.
\end{lemma}
\begin{proof}
The invertible matrix $A=\bigotimes_j A_j$ has size $D$. By Cayley--Hamilton, $I$ is a linear combination of $A,\ldots,A^D$. Since $\tr I=D\ne0$, one of the traces $\tr(A^r)=\prod_j\tr(A_j^r)$ is nonzero.
\end{proof}

\begin{lemma}[Classical registers]\label{lem:wholeclass}
Every available nonnegative matrix on classical indices, including tuples, has block rank one. For a complex table $M$, the support splits into rectangles disjoint on both sides. Rows are proportional or Hermitian orthogonal. In a rectangle of width $m$ the cross ratios have order dividing $\operatorname{lcm}(1,\ldots,m)$.
\end{lemma}
\begin{proof}
Copy the indices and apply the diagonal case of \eqref{eq:kmsform}. Block rank one for $|M|^2$ gives rectangularity. For $|MM^*|^2$ it gives equality in Cauchy--Schwarz for nonorthogonal rows. Within a rectangle apply Lemma~\ref{lem:commontrace} to $\diag(M_{az}\overline{M_{bz}})_z$. Some entrywise power $1\le j\le m$ makes rows $a,b$ nonorthogonal, hence proportional. Every cross ratio then has $j$th power one.
\end{proof}

\begin{lemma}[Controlled paths]\label{lem:weightedpath}
Fix a path of positions, a prefix length and its endpoint blocks. Suppose a controlled family gives the densities $|M\rangle\langle M|$ of the successive factors up to positive scalars. The distinct nonzero product lines over all histories are orthogonal. Their indices and transitions to the next step are classical. Their number is at most the matrix-space dimension.
\end{lemma}
\begin{proof}
First consider any controlled family of orthogonal projections $P_c$. Its Gram matrix $\tr(P_cP_b)$ is nonnegative and has block rank one by Lemma~\ref{lem:wholeclass}. If two projections overlap, their Gram minor vanishes. Equality in Cauchy--Schwarz makes them proportional, hence equal. Thus the support of $\sum_c|P_c\rangle\langle P_c|$ projects onto the span of disjoint projections. Section~\ref{sec:kms} copies their distinct indices, and pairing with $P_c$ reads the index.

For a path, join the two copies of consecutive factors and divide each nonzero density by its trace. The resulting projection records the product line. Two histories on the same line remain on the same line, or both give zero, after the same next factor. Keeping the old index while reading the new one gives the transition.
\end{proof}

\phantomsection\label{sec:releasecone}
To act on one position of a block with isometric inclusion $U:\bigotimes_j X_j\to V$ use
\begin{equation}\label{eq:flatembedding}
          J_j(B)=U(B\otimes I_{h_j})U^*,\qquad h_j=\prod_{k\ne j}\dim X_k .
\end{equation}
Given the algebra projections and $UU^*$, use the left inverse $E_j=J_j^*/h_j$. With the other factors maximally mixed, \eqref{eq:kmschannel} becomes $J_X\Phi E_Y,J_Y\Psi E_X$, preserving idempotence and embedding the fixed algebra. Copying the controls to both sides makes this blockwise.

For $K=J_j/\sqrt{h_j}$ a circuit on position $j$ satisfies
\[
  \tr(A_1\cdots A_l)=h_j^{l/2-1}\tr(K(A_1)\cdots K(A_l)).
\]
Testing the free ends gives open products as well. Traces of the algebra projection and unit give $(\dim X_j)^2$ and $h_j\dim X_j$, supplying the correction by powers. Multiplication identifies the commuting factors with the block algebra and its normalized adjoint separates them. The partial traces of $|A\rangle\langle B|$ are $(B^*A)^\T$ and $AB^*$. Finally, applying $J_jJ_j^*$ to one leg of the full swap exchanges just position $j$ between two copies of the block.

\subsection{Direct sums and matrix factors}\label{sec:pushintrinsic}

To split $X$, solve for actions that can be moved to $Y$,
\[
 \mathcal T_f(X:Y)=
 \{D\in\End(\supp_X f):D_X f=E_Y f
                 \text{ for some }E\in\End(\supp_Y f)\}.
\]
Here $\supp_X f=\im M_X$. Basis changes conjugate the solutions. Call bases certifying if single supports are full and the controlled arrays satisfy Lemma~\ref{lem:ordinaryoperations}.

\begin{lemma}[Transport]\label{lem:pushintrinsic}
For a partition $X,Y,Z$ the space $\mathcal T_f(X:Y)$ equals $\A(X:Y)$ in certifying bases. In any bases the transports to $Y,Z$ are mutual commutants. Their trace projections commute and multiply to the projection onto their common center.
\end{lemma}
\begin{proof}
In each three-pair block of Section~\ref{sec:ordinarycone}, $X=U\otimes V$ shares $U$ with $Y$ and $V$ with $Z$. Both matrix factors transport. Actions moved to disjoint sets commute since their commutator kills $f$. These block algebras already exhaust each other's commutant. Their trace projections kill cross terms and average opposite factors. Conjugation preserves $\tr(AB)$.

For explicit formulas, contract $A_Xf=B_Yf$ against $f^*$. Writing $+$ for inverse on support gives $A=R(B),B=N(A)$ with
\[
  R(B)=\Tr_Y((I\otimes B)\rho_{XY})\rho_X^+,\qquad
  N(A)=\Tr_X((A\otimes I)\rho_{XY})\rho_Y^+ .
\]
Each averages the unshared factor against its state and sends the shared matrix to $\sqrt\eta L^\T\eta^{-1/2}$. Thus $Q=RN$ averages $V$ against $\beta$. Its trace transpose $Q^\circ(A)=\Tr_V(A)\otimes\beta$ gives the trace projection
\[
 E(A)=Q^\circ(A)Q^\circ(I)^{-1},\qquad
 Q^\circ(I)|_{U\otimes V}=(\dim V)I_U\otimes\beta .
\]
\end{proof}

Start with one position per edge. Vary the incident blocks independently, including both ends of a loop. At each end take the column spaces for the different choices. Marginal powers give their projections in certifying bases. Distinct spaces are orthogonal by Lemma~\ref{lem:weightedpath} and span the active space. This gives a direct sum in any basis. Use the dual splitting opposite.

Once supports are full, compute $\mathcal T_f(i:S)$ on each nonzero component for each $i$ and subset $S$ of the other positions. With block and positions fixed, the projections all contain the identity in their ranges. The same Gram argument makes them equal. A nonscalar center splits the block by primitive idempotents. For scalar center and two nonscalar commutants, matrix units split $i$ into two factors, unique up to bases.

Implement the controls by Sections~\ref{sec:kms} and~\ref{sec:releasecone}. Split all labels together, padding by trivial factors. Disjoint ranges identify each child's parent. Rescan supports after each change and restart factorization after a direct sum. On each edge the pair (block count, nontrivial factor count) increases lexicographically and both counts are at most $d$. Discard universally trivial positions.

\subsection{Generalized Pauli bases}\label{sec:kmsterminal}

\begin{lemma}[Rank ratios]\label{lem:kmsminimal}
For a pure state with available density, full single supports and each $\A(i:S)$ scalar or full, put $r(L)=\rank\rho_L$. Fix $j$ with $d_j=\dim X_j>1$ and add the remaining positions in any order. The ratio $r(L+j)/r(L)$ changes once, from $d_j$ to $1/d_j$. At the change $L\to L+i$, $d_i=d_j$ and $i$ is independent of $L$ and dependent on $L+j$. Two nontrivial positions are independent or form a pure pair.
\end{lemma}
\begin{proof}
Scalar transport gives $\rho_{L+j}=\rho_j\otimes\rho_L$. Full transport gives $\rho_{L+j}=|\sqrt{\rho_j}\rangle\langle\sqrt{\rho_j}|\otimes D$ and $\rho_L=\rho_j^\T\otimes D$. Hence the two ratios. Independence persists under restriction and purity forces dependence at the end. At the change
\[
            \frac{r(L+i+j)r(L)}{r(L+i)r(L+j)}=d_j^{-2}.
\]
By symmetry $i$ changes too, with $d_i=d_j$. A dependent pair has full transport both ways, hence equal dimensions and joint rank one.
\end{proof}

\begin{cor}[Even factors at each dimension]\label{cor:evensizes}
For each nonzero block choice the vertex signature factors by position dimension. Each factor on positions of dimension $a>1$ has even arity. Dimensions one contribute scalars.
\end{cor}
\begin{proof}
By Lemma~\ref{lem:kmsminimal}, deleting earlier positions of dimensions other than $d_j$ leaves the ratio for $j$ unchanged. Multiply the ratios to obtain $1=\prod_a r(I_a)$ for the dimension classes $I_a$ \cite[Lemma~5.16]{CompanionFramework}. Thus each cut has rank one and splits off. Its ratios $a,1/a$ occur equally often.
\end{proof}

A position of dimension $d$ fills a whole $d$-dimensional edge. Thus a nonzero choice at an odd vertex uses a smaller position or a scalar at some end.

\begin{lemma}[Pauli lines and flatness]\label{lem:kmslines}
Each unpaired $j$ of dimension $d>1$ has a classical register of $d^2$ orthogonal unitary lines forming an abelian projective group. On registered positions any available normalized pure density $gg^*$ satisfies $|g^*(\bigotimes_j U_{s_j})g|^2\in\{0,1\}$ for unitary representatives. Available positive definite matrices at one such position are scalar. After removing pure pairs every cut has equal nonzero singular values.
\end{lemma}
\begin{proof}
At the change put $S=L+j$, $K=\supp\rho_L$ and $H=\End X_j$. The algebra $B=\A(S:i)\cong\Mat_d$ lies in $H\otimes\End K$. Its projection divided by $d^2$ is an available density by Theorem~\ref{th:kms}. The shared pair at $i$ gives
\[
 \rho_S^{1/2}B\rho_S^{1/2}
    =\{\Tr_i((I\otimes A)\rho_{S+i}):A\in\End X_i\}.
\]
Since $\rho_S=\rho_j\otimes\rho_L$, filtering is separate. Tracing out either factor on the right gives multiples of the other marginal by independence of $i$ from each. Thus only scalars in $B$ act on one factor alone. The shared pair at $j$ gives operator rank $d^2$ across $j\,|\,L+i$, so the $H$ support is full.

Apply \eqref{eq:kmsform} to the projection density. The product $I\otimes I\in B$ lies in one block since cross terms are forbidden. Its shared dimension is one. Both multiplicities are one by the scalar intersections above. Thus the controlled decomposition $H=\bigoplus_s W_s$ includes $W_0=\C I$.

For orthonormal bases $\mathcal U_s$ of $W_s$, copy the indices and pair a product with its conjugate to form
\[
 M(s,t,v)=\sum_{U\in\mathcal U_s,V\in\mathcal U_t}
                  \|\operatorname{proj}_{W_v}(U^*V)\|^2 .
\]
Row $(0,v)$ has support $\{v\}$. Rectangularity forces every nonzero row to have singleton support. For $0\ne U\in W_s$, $\tr(U^*U)>0$ therefore gives $U^*W_s\subseteq\C I$. Thus $U$ is proportional to a unitary and spans $W_s$. The $d^2$ lines are closed under division, so they form a group with $dM(s,t,v)=\one[sv=t]$. Now $\sum_v M(s,v,t)M(t,v,s)$ tests $st=ts$. Its full identity row and column force commutativity by rectangularity.

Two lists at one position agree. Their products contain both lists since each contains $I$. Distinct product lines are orthogonal by Lemma~\ref{lem:weightedpath}, and either list is a basis.

For an available state $D$ put $z(s)=|\tr(D\bigotimes_j U_{s_j})|^2$. If $z(s)>0$, rows $1,s$ of $z(uv)$ overlap. They are proportional by Lemma~\ref{lem:wholeclass} and have equal sums by translation. Thus $z(s)=z(1)=1$. For faithful $D$ on one position, equality in Cauchy--Schwarz forces $U_s$ scalar, so orthogonality gives $D=I/d$. Both rank formulas preserve flatness when adding a position.
\end{proof}

Contraction with $\bar U_s/d$ reads a coefficient in this basis. For control the line projectors suffice.

%% file: sec/4_recovery.tex
\subsection{Pauli lines and cycle traces}\label{sec:wholealg}

A position paired in one local choice may be unpaired in another. We recover the bases over all choices before fixing $c$.

\phantomsection\label{sec:kmspaths}\label{sec:identityline}

A pure pair has joint cut rank one. For unpaired $j$ take $L+i$ minimal on which $j$ depends. Putting each member last in Lemma~\ref{lem:kmsminimal} shows it is independent of the rest, so $L+j$ has full support. By Lemma~\ref{lem:kmslines}, $B=\mathcal T_f(L+j:i)$ has dimension $d_j^2$ and as many matched blocks. Thus for $H_j=\End X_j$,
\[
             B=\bigoplus_s\C(P_s\otimes R_s)
\]
with $P_s$ a basis of $H_j$ and $R_s$ independent by disjoint supports. Solve $(D\otimes I)B\subseteq B$ for $D\in\End H_j$. Independence says exactly $DP_s\in\C P_s$. Common eigenlines of this diagonal algebra recover the lines in any basis \cite[Lemma~8.1]{CompanionFramework}.

Mark the identity everywhere and call a position \emph{registered} once it has a full Pauli basis. Send $P^{-\T}$ across an edge. For incoming dual dimension $a$ use
\begin{equation}\label{eq:pushchannel}
      \Lambda(D)=
      \begin{cases}
           WDW^{-1} &\text{on a pure pair with matrix }W,\\
           (\tr D/a)I &\text{on a product marginal}.
      \end{cases}
\end{equation}
This is $R(E_{\mathrm{in}:\mathrm{out}}(D^\T))$ in Lemma~\ref{lem:pushintrinsic} with the incoming trace projection. Discard zero images. Only the identity passes a product step. Pure pairs transmit bases since a registered end forces a scalar Gram matrix by Lemma~\ref{lem:kmslines}. Arriving bases agree, so one propagation per position suffices.

To control these lists as blocks vary, order the other positions. At each step $L,L+i$ take the projection onto $\A(L+j:i)$ extended by zero, normalize by trace and apply Theorem~\ref{th:kms} across $H=H_j$ versus the rest. With $Q$ projecting onto $\C I_{X_j}$, the center on $H$ is
\[
 C=\begin{cases}
     \C Q &\text{before the rank ratio changes},\\
     \text{the Pauli diagonal algebra}&\text{at an unpaired change},\\
     \C I_H&\text{otherwise}.
   \end{cases}
\]
Before the change the algebra has factor $I_{X_j}$. At the change use Lemma~\ref{lem:kmslines} or the full algebra of a pure pair. Afterwards a pure pair inside $L+j$ splits off and its vectorized projector has full Schmidt rank at $H$.

Rearranging $|A\rangle\langle B|$ as $Z\mapsto AZB^*$ interchanges the scalar cases and preserves the diagonal one. Indeed Pauli conjugations distinguish lines by characters since only scalars commute with a basis. Multiply $C$ by its rearrangement. The image, read from the support of multiplication times its adjoint, retains just $Q$ or the full diagonal. Copy by Section~\ref{sec:kms}. Multiplication merges lists since full bases agree and contain $I$. Lemma~\ref{lem:weightedpath} collects the distinct products and images over all choices.

\phantomsection\label{sec:pushcycles}

Fix $c$. Unregistered nontrivial positions are paired at both ends, forming cycles. With local scalars collected in $\alpha(c)$ the contribution is
\[
             F(c)=\alpha(c)\,Z_c^{\rm reg}
                      \prod_C\tr(W_{C,1}\cdots W_{C,l_C}),
\]
where $Z_c^{\rm reg}$ contracts the normalized registered factors and the $W_{C,j}$ follow cycle order.

For a partial assignment we need to know which cycles might have zero trace. Fix an incoming block and a position of dimension $a>1$. Follow a proposed sequence of partners and compose \eqref{eq:pushchannel} to get $\Lambda$. The support of $\Lambda^*\Lambda$ is all of $\End(\C^a)$ if every step is pure, and the scalar line after a product step. These projections are distinct and overlap. Lemma~\ref{lem:weightedpath} therefore forbids the two outcomes on the same sequence. In particular if two continuations first disagreed on the partner at a position, following the first partner would give exactly these two outcomes. Thus each pure prefix determines the next partner or its absence.

From each oriented start follow partners until one is missing or a position repeats. Keep returns to the start. This polynomial list covers all pure cycles. In forming the list we let separate visits choose their local blocks independently. In evaluating the graph they will read the same edge variables. A route passes if it contains a product step or its pure return matrix has nonzero trace.

At fixed endpoints and length Lemma~\ref{lem:weightedpath} gives orthogonal lines of prefix maps. All maps send $I_a$ to $I_b$. This fixes the scale on each line. In vector coordinates let $v$ represent the functional $\Lambda\mapsto\tr(\Lambda(I_a))/b$. For the line projector $P$ we have $v^*\Lambda=1$, hence
\[
        Pv=\frac{\Lambda}{\|\Lambda\|^2},
        \qquad \Lambda=\frac{Pv}{v^*Pv}.
\]
Diagonal powers make the quotient available under classical control. This computation in characteristic zero recovers a single map however many paths give its line.

For reduction modulo a prime we need a pairing without complex conjugation. Write $\Lambda^\circ$ for the transpose under $\tr(AB)$. It is inverse conjugation on a pure step and $b/a$ times the reverse normalized trace on a product step. A normalized trace overlaps every unital map and so occurs alone. For pure prefixes form the products $\Lambda_u^\circ\Lambda_v$ with independently chosen indices. They include $I$ and a product proportional to $I$ must equal it by unitality. Every other line is orthogonal to $I$ by Lemma~\ref{lem:weightedpath}. Thus
\[
  \tr(\Lambda_u^\circ\Lambda_v)=
   \begin{cases}
     0&\Lambda_u\ne\Lambda_v,\\
     a^2&\Lambda_u=\Lambda_v\text{ is a conjugation},\\
     b/a&\Lambda_u=\Lambda_v\text{ is a normalized trace}.
   \end{cases}
\]
These equalities are invariant under changes of endpoint bases.

A pure return is $W\otimes W^{-\T}$. Closing one side gives
\[
 \begin{array}{c|cc}
     &\Tr_1\Lambda & \Tr_2(\Lambda^m)\\ \hline
   \text{pure}&\tr(W)W^{-\T}& W^m\tr(W^{-m})\\
   \text{product}& I/a&I/a
 \end{array}
\]
The first column is invertible exactly for a passing route. Section~\ref{sec:intrinsicfinite} uses this column to test cycles over the residue field. Section~\ref{sec:finitepairs} uses the second to recover a power of the return itself.

\subsection{The registered contraction}\label{sec:registeredvalue}

A Pauli word survives at a normalized registered tensor $g$ when its expectation is nonzero, equivalently when it preserves $\C g$ by Lemma~\ref{lem:kmslines}. The survivors form a subgroup $S$. Their lifts commute since scalar commutators fix $g$. Conversely their commutant preserves $gg^*$ by Pauli expansion. On bits a surviving word in $Y,I$ forces even $X,Z$ weight on its $Y$ positions in every survivor \cite{Zhou}.

On a subset $L$ of dimension $D_L$, Parseval counts $D_L\tr(\rho_L^2)=D_L/r(L)$ survivors supported there. No singleton survives, nor a pair off pure pairs. Dividing by the kernel count gives $d_i r(L-i)/r(L)$ letters at $i\in L$, one or all by Lemma~\ref{lem:kmsminimal}. On a minimal nonempty support each letter therefore determines the word isomorphically. Cancelling letters by such words inside the current support generates $S$ separately by letter group type.

Choose $L$ maximal of full rank. Each further addition divides rank by its dimension down to one. Thus $D_L=D_{L^c}$ and both cuts are full. Neither side supports a nonidentity word, so counting gives a bijection from $S$ to either half. The signature matrix is proportional to a unitary matching Pauli lines.

On each registered edge take determinant-one lifts $P_s,P_s^{-\T}$ at opposite ends, using identity elsewhere. For fixed compatible blocks $c$ put
\[
 A(c,s)=\prod_v\left\langle g_{v,c},
             \left(\bigotimes_{j\text{ at }v}P_{j,s}\right)g_{v,c}\right\rangle,
       \qquad H_c=\{s:A(c,s)\ne0\}.
\]
Set incompatible entries to zero. Opposite scalars cancel even on loops, so $A(c,-)$ is a character on $H_c$. On an edge of dimension $a$ put $\Phi=\sum_i e_i\otimes e_i$. Orthogonality gives $\sum_s P_s\otimes P_s^{-\T}=a\Phi\Phi^*$. Multiplying over the edges, with $D$ the product of their registered dimensions, gives
\begin{equation}\label{eq:phaseunit}
 D\,|Z_c^{\rm reg}|^2=\sum_s A(c,s)=
   \begin{cases}
      |H_c|&\text{if the character is trivial},\\
      0&\text{otherwise}.
   \end{cases}
\end{equation}
A rearranged line projector times $a$ retains $s$, making $A$ available. Squared projections test local survival.

Inserting Pauli letters $t$ twists $A$ in \eqref{eq:phaseunit} by their commutator character. The pairing on the $D^2$ insertions is perfect since only scalars commute with a matrix basis. Every character of $H_c$ extends, so exactly $D^2/|H_c|$ insertions survive. They form one orbit. Indeed the local groups $S$ have product order $D^2$ and translate insertions by endpoint differences with kernel $H_c$. The resulting phase factors have bounded order by determinant normalization.

For the phase itself we choose dual bases, following \cite[Theorem~1]{VDDGraph} and \cite[Proposition~4.2]{Oum}. A quadratic phase has $q(0)=1$ and $B(u,x)=q(x+u)/(q(x)q(u))$ a bicharacter. Repeated addition bounds orders by twice the exponent.

\begin{lemma}[Paired bases]\label{lem:pairedframes}
For fixed blocks subdivide registered loops by identities. In polynomial time one can choose dual bases making each registered table a nonzero constant times a full-support quadratic phase. For their product $q$, $H_c\simeq\operatorname{rad} B$ and $A(c,u)=q(u)^{-1}$. This works over splitting fields after good reduction.
\end{lemma}
\begin{proof}
In each primary part of a line group $G$, pair a maximal-order element with one giving a primitive root of that order $h$ under the commutator $b$. Split off $C_h^2$ orthogonally and repeat. Thus $G=B_0\times\widehat B_0$ with $|B_0|$ the dimension. Take inverse transposes opposite.

For $h=\ell^r$ write $G[t]=\ker t$. The quotient
\[
          V_h(G)=G[h]\big/\bigl(G[h/\ell]+\ell G[\ell h]\bigr)
\]
retains the order-$h$ planes over $\FF_\ell$ with pairing $b^{h/\ell}$. The bijection to either half of a full cut splits $S$ off, so $V_h(S)$ embeds as a Lagrangian. Choose a line in each plane, common across an edge, keeping their sum $L$ disjoint from $V_h(S)$ at each vertex. In the next plane $P$ the forbidden subspace is the projection of $V_h(S)\cap(L\oplus P)$. It is isotropic since $L$ is. Each end therefore excludes at most one line. Try the axes and their sum. Subdivision keeps the ends distinct and simply matches labels.

Lift to primitive cyclic directions. Their product complements $S$ since the inclusion of the abstract direct sum is invertible on every $V_h$. Indeed modulo $\ell$ it is block triangular by cyclic size with these diagonal blocks. Surjectivity lifts by iteration and orders agree.

Use these directions as diagonals and rescale generators of both axes to their orders. Translate a common eigenvector by complementary generators. Distinct eigencharacters give a basis, taken dual opposite. Up to scalar, words act by $e_x\mapsto\alpha(x)e_{x+u}$ for a character $\alpha$. Every shift occurs once in $S$, forcing full support. Normalizing at zero gives $q_v(x+u)=q_v(x)q_v(u)\alpha(x)$, hence a bicharacter by symmetry. Local characters match inversely exactly when $B(u,-)=1$. Opposite scalars cancel, giving eigenvalue product $q(u)^{-1}$. All local groups and root orders are bounded.
\end{proof}

\begin{lemma}[Quadratic evaluation on finite abelian groups {\cite[Lemma~8.9]{CompanionFramework}}]\label{lem:gauss}
Fix finitely many finite abelian groups and local weights. Suppose each weight is zero or a constant times a translated quadratic phase on a coset, zero elsewhere. Holant and counting CSP are polynomial-time evaluable over $\C$ and over finite fields containing the values with characteristic prime to twice every group order.
\end{lemma}
\begin{proof}
Smith normal form \cite{Cohen} solves the coset constraints. Translate by one solution and save its weight. Sum the remaining phase $\phi$ on $G$. If $B=1$, use character orthogonality. Otherwise choose a multiple $x$ of a generator so $\chi=B(x,-)$ has prime order $\ell$. Set $H=\ker\chi$.

If $x\notin H$, sum on $H$ and multiply by $\sum_{0\le j<\ell}\phi(jx)$ using these coset representatives. Otherwise translation by $x$ on $r+H$ has multiplier $\phi(x)\chi(r)$. Recurse on the unique coset of multiplier one if present, returning zero otherwise. Use one generator outside $H$ to adjust the others into $H$, then replace it by its $\ell$-multiple. At most $\log_2|G|$ steps with bounded orders give polynomial bit cost. Restore the saved factors.
\end{proof}

For the registered contraction start on the whole edge group and restore the entries at zero. Multiplying by $\alpha(c)$ and the cycle traces gives $F(c)$.

%% file: sec/5_orbits.tex
\section{Recovering the blocks modulo a prime}\label{sec:wholeproof}

Fix a connected passing grid $x$ with dimensions and arities bounded by $d,k\ge2$. At a prime of integrality write $K$ for the residue field, $Q=|K|$ and $\nu(p)=1$. An integral entry survives exactly when its valuation is zero.

The bases splitting a balanced tuple $y$ can introduce denominators. We therefore compute a closed representative $z$ directly from $\bar x$ and solve the splitting equations on $z$. To justify this, we put $y$ in integral coordinates and discard vanishing edge spaces. The resulting tuple $w$ reduces to $z$ up to paired basis changes (Section~\ref{sec:smithcompare}).

\subsection{Computing the closed orbit}\label{sec:twobase}\label{sec:flaglp}\label{sec:modlp}

\begin{theorem}[Computing a closed representative]\label{th:flaglp}
For bounded dimensions and arities, given the vertex tables over $K$, we can find a tuple over $K$ in the unique geometrically closed orbit in their orbit closure in time polynomial in the graph size and $Q$. The edge groups act dually at opposite ends. All closed contractions, including cover values, are preserved.
\end{theorem}
\begin{proof}
Give the basis vectors on an edge integer weights $x_s$ and the duals opposite weights. Scaling by $t^{x_s}$ defines a cocharacter. The limit at zero keeps the entries of weight zero and exists precisely when every nonzero vertex satisfies
\begin{equation}\label{eq:localflagineq}
             h_f(x)=\min_{f_{s_1,\ldots,s_l}\ne0}\sum_i x_{i,s_i}\ \ge0 .
\end{equation}
The spans of vectors of weight at least $a$ form a weighted flag. The minimum is the filtration degree of $f$, so it depends only on these flags.

Start with one block per edge. At a vertex enumerate full flags in the current blocks at every incidence, including the two ends of a loop. For each choice the ordered weights in $[-1,1]$ satisfying \eqref{eq:localflagineq} form a polytope. Our linear program assigns a probability distribution to the resulting list of polytope vertices at each graph vertex.

The two ends of a block $W$ must give the same flag. View both random flags $y$ on $W$ by reversing the dual action. Pair two flags by the dot product in a basis adapted to both, obtained by splitting their successive intersections \cite{CornutFlags}. For each subspace $U\subseteq W$, let $e_U$ have weight one on $U$ and zero on the quotient. Equate the two expectations of $(e_U,y)$. Any compatible weighting gives a feasible distribution by rescaling and convex decomposition in its chosen flags.

To recover a weighting, minimize $\mathbb E\,d(x,y)^2$ on each block, where $d(x,y)^2=(x,x)+(y,y)-2(x,y)$. The two ends give the same objective up to a constant, since every $x$ is a constant plus positive multiples of the steps $e_U$. In a fixed basis for $x$,
\[
        (x,e_U)=\min_{I:\Delta_I(U)\ne0}\sum_{s\in I}x_s
\]
with $\Delta_I(U)$ the maximal minors of a frame for $U$. Indeed greedy row selection from lightest to heaviest leaves exactly $\dim(U\cap W')$ rows for each upper step $W'$. Thus the pairing with any fixed $z$ is concave in the weights of $x$. In a common basis for $u,y$, put $u_t=(1-t)u+ty$. Expanding the square gives
\begin{equation}\label{eq:flagcat}
 d(u_t,z)^2\le(1-t)d(u,z)^2+t d(y,z)^2-t(1-t)d(u,y)^2 .
\end{equation}
This proves uniqueness. On each of finitely many ordered cones the objective is a coercive quadratic. Trying all ties of adjacent weights gives its minimum with rational weights of polynomial bit length.

At a vertex, squared distances add, so the separate minimizers form the joint minimizer $x$. Choose a nearest feasible tuple $u$ to $x$. For each sample $y$, the segment $u_t$ stays feasible by \eqref{eq:localflagineq} in common bases. Thus $d(u_t,x)^2\ge d(u,x)^2$. Using \eqref{eq:flagcat} and letting $t\downarrow0$ gives
\[
 d(u,x)^2\le d(y,x)^2-d(u,y)^2 .
\]
The right side has nonpositive expectation by minimality of $x$. Hence $x=u$.

To find a split, maximize $\mathbb E(z,y)$ for each $z=e_L-e_W/\dim W$ with $L$ a line in $W$. A nonscalar weighting gives a positive value for a top line. Conversely a positive value excludes a scalar minimizer, since moving it by $\epsilon z$ decreases the objective by $2\epsilon\mathbb E(z,y)-\epsilon^2(z,z)$ for small $\epsilon>0$. If no split exists, keep the same constraints and maximize the sum of the weights of present block tuples using scalar block weights. A positive value erases a tuple. Clear denominators and take the limit. The lists have size $Q^{O_{d,k}(1)}$. There are linearly many splits and at most linearly many erasures between splits.

At termination every $K$-cocharacter of the block group admitting a limit fixes the tuple. Perfection of $K$ gives geometric closedness for this group \cite[Corollary~4.11]{BMRTclosed}. It is the centralizer of the splitting tori, which fix the tuple. The fixed-point criterion \cite[Proposition~4.1 and Remark~4.2(iii)]{BGMorbit} gives full closedness. Closed contractions are polynomial invariants.
\end{proof}

%% file: sec/5_weights.tex
\subsection{Rescaling the two ends of an edge}\label{sec:wholeweights}\label{sec:filterextension}

Let $y$ be a nonzero balanced representative of $x$. A rescaling at one end of an edge must be offset at the other. We first determine which rescalings can move between positions of a vertex. A torus is a connected algebraic group of diagonal rescalings in suitable bases.

On each active edge take the span $L_e$ of $m(U)=U^{\otimes3}\otimes\bar U^{\otimes3}$ over algebraic unitary returns in the cone. Adjoin algebraic unitaries $W$ with $m(W)\in L_e$ and their adjoints. Expanding each occurrence preserves \eqref{eq:ordinaryidentity}, of degree three in each of the table and its conjugate. Lemma~\ref{lem:ordinarycone} applies since its partition depends only on the boundary. Repeat until the spans stabilize, after at most $\sum_e(\dim V_e)^{12}$ strict increases. Use these enlarged cones in Section~\ref{sec:structure}.

\begin{lemma}[Uniform powers]\label{lem:filterextension}
Let $\mathcal G_e$ be the group of invertible returns in the enlarged cone. Some $M(d)>0$ sends every element by powering into $\mathcal G_e^\circ$. In algebraic orthonormal coordinates diagonalizing an adjoint-stable maximal torus, that torus belongs to a finite list depending only on $d$.
\end{lemma}
\begin{proof}
Algebraic points are dense since each degree of the cone ideal is defined over $\alg$. Positive powers put the positive polar factor in $\mathcal G_e^\circ$. Diagonalize the unitary factor $U$ with eigenvalues $z$. Define $D_z$ by
\[
     w^\alpha=w^\beta\quad\text{whenever }z^\alpha=z^\beta,
     \qquad |\alpha|=|\beta|=6,\quad\alpha,\beta\in\mathbb N^{\dim V_e}.
\]
For algebraic unitary $W=\diag(w)$ in $D_z$, clearing denominators makes $m(W)$ scalar on each eigenspace of $m(U)$. Hence $m(W)\in\Span\{m(U^j)\}\subseteq L_e$. Such points are dense by Smith form, giving $D_z\subseteq\mathcal G_e$. Take a common exponent of the component groups for the finitely many equation lists. For generic $z$ in a maximal torus $T$ each equation holding at $z$ holds on $T$, so $T=D_z^\circ$ by maximality.
\end{proof}

\phantomsection\label{sec:centralweights}
At a vertex with ends $L$, let $f$ be its normalized active signature and $\rho_i$ the marginal at $i$. Equip the Hermitian generators $\mathfrak g_i=\{Y=Y^*: e^{tY}\text{ available for }t\in\R\}$ with bracket $\mathrm i[Y,Z]$. Put
\[
 \mathfrak h_i=\{Y\in\mathfrak g_i:[Y,\rho_i]=0\},\qquad
 H_i=\{Y_i f:Y\in\mathfrak h_i\}.
\]
Full support identifies the two spaces isometrically for the inner product $\Re\tr(\rho_iYZ)$. Balance identifies opposite $\mathfrak h_i$ by transpose. We call an action shared if it gives the same vector at two positions.

\begin{lemma}[Shared actions]\label{lem:mobiuslog}
If $|L|\ge2$, then $H_i=\sum_{j\ne i}(H_i\cap H_j)$.
\end{lemma}
\begin{proof}
For $u_S=(\log\rho_S)f$ on support, Schmidt decomposition gives $u_S=u_{L-S}$ and $u_\varnothing=0$. Let $P_{iS}$ project onto $\supp\rho_{S+i}$ for $i\notin S$. The matched form gives
\[
 D_{i,S}=\log\Tr_S((I\otimes\rho_S)P_{iS})\in\mathfrak h_i,\qquad
 D_{i,S}f=u_i+u_S-u_{S+i}.
\]
Indeed the partial trace in block $a$ is $p_a\eta_a^2\otimes I$, with available powers. Adding $j$ to $S$ changes the right side by $u_{S+i}+u_{S+j}-u_{S+i+j}-u_S$. Symmetry in $i,j$ makes each increment shared. They sum to $2u_i$.

Now apply this to normalized $e^{tY_i/2}f$ for $Y\in\mathfrak h_i$. Its log marginal at $i$ is $\log\rho_i+tY$ up to a scalar. For generic $t$ the eigenspaces are joint eigenspaces of $\rho_i,Y$, so the increments at $i$ commute with $Y$. Cancel the filter in each shared action. Partial trace shows commutation with the original marginals. Subtract the decomposition of $\log\rho_i$ and use that scalars are shared.
\end{proof}

\begin{lemma}[Orthogonal decomposition]\label{lem:sharedprojections}
The orthogonal projections onto the $H_i$ commute. Each joint summand of $\sum_i H_i$ occurs at least twice. The same holds for the centers acting on $f$. Each nonabelian simple ideal is shared by exactly one pair under a Lie anti-isomorphism.
\end{lemma}
\begin{proof}
Project $Y_i f$ onto $H_j$ by $N(Y)_j f$ from Lemma~\ref{lem:pushintrinsic}. Indeed averaging the unshared factor preserves commutation with $\eta$. Thus $N(Y)$ commutes with $\rho_j$ and is the Hermitian derivative at zero of
\[
       \rho_j^{-1/2}\Tr_i[(e^{sY}\otimes I)\rho_{ij}]\rho_j^{-1/2}.
\]
Pair with $\mathfrak h_j$ to verify the projection. Transport back gives the same vector via $RN(Y)\in\mathfrak h_i$. Hence each projection preserves every other image. Lemma~\ref{lem:mobiuslog} excludes singletons.

Actions shared with distinct partners commute since we can move them to different positions. Moving two to the same partner reverses brackets. The shared subalgebras are therefore commuting ideals spanning $\mathfrak h_i$. This proves the claim for simple ideals. The invariant inner product makes the center orthogonal to the derived algebra, so projections preserve centers.
\end{proof}

\begin{prop}[Compatible maximal tori]\label{prop:sharedcartans}
We can choose maximal commuting subspaces $\mathfrak t_i\subseteq\mathfrak g_i$ containing $\log\rho_i$ and agreeing by transpose across edges. At each vertex of arity at least two their actions are orthogonal sums of shared subspaces. In particular the solutions of
\begin{equation}\label{eq:sharedannihilator}
                 \sum_{i\in L}(Y_i)_i f=0,\qquad Y_i\in\mathfrak t_i ,
\end{equation}
project onto every factor.
\end{prop}
\begin{proof}
Keep the centers. Follow a simple ideal alternately to its partner and across an edge. A cycle composes an even number of anti-isomorphisms, giving an automorphism. Transport an invariant maximal abelian subalgebra around it.

Take a largest invariant abelian subalgebra. If its centralizer is larger, the orthogonal complement there for the negative Killing form contains an invariant line or rotation plane. A line enlarges the subalgebra. For a rotation eigenvector $z$, either $[z,\bar z]$ gives a fixed line or the plane is abelian.

The resulting subspaces contain $\log\rho_i$, so are maximal also in $\mathfrak g_i$. Lemma~\ref{lem:sharedprojections} restricts to them. Cancel each prescribed summand at another occurrence.
\end{proof}

\begin{cor}[Weight spaces]\label{cor:sharedeigenblocks}
Let $X_i=\bigoplus_{a\in A_i}X_{i,a}$ be the joint eigenspaces of $\mathfrak t_i$. Each nonzero component $f_{\mathbf a}$ has uniform marginals on its indicated spaces after normalization. Its labels at all but one position determine the missing label.
\end{cor}
\begin{proof}
Filter by $\exp(Y_i/2)$ independently. The symmetries \eqref{eq:sharedannihilator} persist. Exponentiating at imaginary time shows that each new marginal commutes with $\mathfrak t_i$. Its logarithm belongs to $\mathfrak g_i$ by positive powers, hence to $\mathfrak t_i$. The unnormalized marginal is scalar on each $X_{i,a_i}$. Compare coefficients of the distinct exponentials $\exp(\sum_j a_j(Y_j))$ to get uniformity. Every supported tuple satisfies $\sum_i a_i(Y_i)=0$ on \eqref{eq:sharedannihilator}, so surjectivity distinguishes the missing label. A unary vertex has active dimension one.
\end{proof}

Adjoint closure makes $\mathcal G_e$ reductive. The closure of $\exp(\mathfrak t_e)$ is a maximal torus $\mathbf T_e$ since its Lie centralizer is the complexification of $\mathfrak t_e$. Integral cocharacters span its real weight functions \cite{BorelGroups}. For algebraic input use real quantifier elimination on commutation with $\rho_i$, maximality by centralizers, dual agreement and sharing. Centrality in $\mathfrak h_i$ ensures every choice contains $\log\rho_i$.

%% file: sec/5_phases.tex
\subsection{Finite local forms}\label{sec:wholefinite}\label{sec:finitepairs}

Split edges in incidence and position order as in Sections~\ref{sec:pushintrinsic} and~\ref{sec:kmspaths}. To exclude primes independently of graph size we first bound the local signatures up to scalars.

\begin{prop}[Simultaneous finite forms]\label{prop:finitepairs}
There are unitary bases on the positions, dual across edges, in which the tori are diagonal and
\[
       \left(\bigotimes_{i\in v}D_i\right)f_{v,c}=\lambda_{v,c}\psi_{v,c}
\]
for every nonzero block tuple $c$ at $v$. Here $D_i\in\mathbf T_{e(i)}$ is chosen once per incidence. The $\psi_{v,c}$ belong to a finite list over $\alg$ depending only on $d,k$. Restricting to position weights takes coordinate sections with the same scalar.
\end{prop}
\begin{proof}
A positive definite return $D$ preserves every block $P_a$. Indeed $(\tr(P_aDP_bD))_{a,b}$ is the Gram matrix of the independent $D^{1/2}P_aD^{1/2}$ and has block rank one, hence is diagonal. Inside $U\otimes V$ swap the $U$ factors of $D\otimes I$ by Section~\ref{sec:releasecone}. The result is positive definite and matched by Lemma~\ref{lem:ordinaryoperations}. Full rank in \eqref{eq:kmsform} forces one block and a trivial shared pair. Tracing out the idle factors splits $D$ across $U,V$.

Thus tori act by products and, on registered positions, by scalars by Lemma~\ref{lem:kmslines}. The determinant-one Pauli lifts have bounded order as a group, hence finitely many unitary representation types. Their word expectations are zero or eigenvalues and determine the registered densities.

For an unregistered pair the positive definite conditional marginals at each fixed incoming block have a positive Gram matrix of block rank one. Normalized, they all equal the corresponding factor of $\rho_i$. Thus the incidence filters $\rho_i^{-1/4}$ in the tori make every pair $W$ unitary up to scale, since $(WW^*)^{-1/4}W(W^*W)^{-1/4}$ is unitary. Each pair identifies the projective torus actions in dual coordinates. Extend an action from either end by \eqref{eq:sharedannihilator}. Its traceless parts satisfy $AW+WB^\T=cW$, so multiplying by $W^{-1}$ and taking traces gives $c=0$. The filters commute with these actions.

Fix an oriented edge, a block and an unregistered position of dimension greater than one. By Section~\ref{sec:pushcycles} this determines the sequence of edges and positions. Every state has a predecessor by full support, so the shift permutes the finite set of sequences. Reversal pairs distinct cycles, since a reflection would fix an oriented edge or pair a position with itself. Choose one direction and one cut per reversal pair. A period goes once around the cycle.

Follow one period from each block at the cut, allowing product steps. Sample each local tuple given its incoming block by squared norms before filtering. Balance restores the initial block law $\pi$ after one period. If $K$ is the one-period transition matrix, $\pi(x)K(x,y)$ is therefore a circulation. Every positive transition lies on a simple cycle of length at most $d$. Repeating this cycle extends the transition to a return of $q=d!$ periods.

At a fixed block $x$ all these returns are normalized traces or all are conjugations. In the latter case at most $d^2$ unitary lines occur at each length by Lemma~\ref{lem:weightedpath}, since conjugations have inner product $|\tr(U^*V)|^2$. Compare two $q$-period returns $U,V$. Among
\[
                   U^{d^2-j}V^j \qquad(0\le j\le d^2)
\]
two agree projectively. Cancelling the common prefix and suffix gives $[U]^a=[V]^a$ for some $1\le a\le d^2$. Thus for every multiple $m$ of $m_0=\operatorname{lcm}(1,\ldots,d^2)$, $A_x=[U]^m$ depends only on $x$. Complete a period $P:x\to y$ to a return $ZP$. Cutting the same return at $y$ gives $PZ$, whence
\begin{equation}\label{eq:periodpower}
                         [P]A_x[P]^{-1}=A_y .
\end{equation}

To compare different lengths we need a projectively trivial loop of bounded length. At a cut $c$ take one $U$ per pure return block. Lemma~\ref{lem:commontrace} applied to $U^{-m_0}$ gives $r\le d^d$ with all $\tr(U^{-m_c})\ne0$ for $m_c=m_0r$. Repeat each return $m_c$ times with its labels fixed. The second column in Section~\ref{sec:pushcycles} gives $U^{m_c}\tr(U^{-m_c})$ or a positive scalar identity. The first expression depends only on $[U]^{m_c}$. Thus summing the histories gives a positive multiple of one invertible matrix in each block. Restore identity on all other positions and call the resulting edge matrix $T_c$.

From now on we power $T_c$ itself. This requires no further trace test. Each pair identifies the projective torus actions on its two positions, so within every block the return permutes the weight spaces of the selected position. Its $d!$th power fixes each such space and commutes with the whole incidence torus. Another $M(d)$th power enters $\mathcal G_e^\circ$ by Lemma~\ref{lem:filterextension} and hence lies in the self-centralizing maximal torus. Take
\[
             m=m_0\operatorname{lcm}(1,\ldots,d^d)\,d!\,M(d),\qquad h=mq .
\]
The unitary part of $T_c^{m/m_c}$ acts by $A_x$ projectively on each pure return block and trivially elsewhere. An unregistered pure return at this cut can repeat forever, so it has the chosen sequence.

Insert an inverse $h$th root of this unitary in the torus at each cut. Repeat $U$ exactly $m$ times and move all insertions back along the original path to $x$. The corrected product has class $A_x\prod_j D_j$, where the transported insertions $D_j$ lie in the same projective torus as $A_x$. The chosen cut is visited $h$ times. Each such visit gives $D_j^h=A_x^{-1}$ by \eqref{eq:periodpower}. Other cuts act on other positions or blocks, so their $D_j^h$ are trivial. Consequently $(A_x\prod_jD_j)^h=A_x^h A_x^{-h}=1$. Only the powered return $A_x$ has to commute with the insertions.

We now have a loop of $h^2$ periods in the identity class. Appending copies makes any finite list of loops with congruent lengths modulo $h^2$ equally long. Orthogonality still applies, giving at most $d^2$ directions per residue. A finite submonoid of a group contains inverses by taking powers. The projective loops therefore form a group of order at most $h^2d^2$. Determinant-one lifts cost a factor at most $d$. Choose a stabilizer representation on one weight space per orbit and transport by coset representatives, giving finitely many algebraic unitary models. Transport bases along fixed paths and dual bases in reverse. Closing two paths by the same return puts each transition projectively in the initial loop group. Absorb scalars in $\lambda_{v,c}$.
\end{proof}

\subsection{Scalar factors on covers}\label{sec:phasetorus}\label{sec:integralmodel}

When several block tuples have the same weight, we also need their relative scalars.

\begin{lemma}[Products on a classical support]\label{lem:fullclassproduct}
Let $w$ be an available scalar table whose support projects onto every label set. For some $N>0$ bounded by the format there are available nowhere-zero unary tables $u_i$ with
\begin{equation}\label{eq:fullclassproduct}
                      w(c)^N=\prod_i u_i(c_i)\qquad(c\in\supp w).
\end{equation}
They can be positive when $w$ is positive on its support. On complete physical blocks their scalar actions belong to the incident tori after a further power bounded by dimension.
\end{lemma}
\begin{proof}
Use the first label for rows. A bounded entrywise power gives block rank one by Lemma~\ref{lem:wholeclass}. Another makes all row sums nonzero by Lemma~\ref{lem:commontrace} on the diagonals of nonzero entries. Divide by row sums. Each column is now constant on its support. Average there and repeat on the remaining labels. Copying and diagonal powers give the divisions and support indicators. The operator $\sum_b u_i(b)P_b$ commutes with the torus by Proposition~\ref{prop:finitepairs}. A bounded power enters the identity component by Lemma~\ref{lem:filterextension}, hence the torus by self-centralization.
\end{proof}

Normalize $\psi_{v,c}$ to unit length, dividing determinant-one pair matrices by the square root of their dimension. Apply Lemma~\ref{lem:fullclassproduct} to the squared norms, which have full projections. Absorb magnitudes by positive roots in the incidence tori. Writing $R_v$ for the block support gives
\begin{equation}\label{eq:unitphases}
 y_v=\left(\bigotimes_{i\in v}H_i\right)f_v,\quad
 f_v=\sum_{c\in R_v}\lambda_{v,c}\psi_{v,c},\quad
 H_i\in\mathbf T_{e(i)},\quad |\lambda_{v,c}|=1 .
\end{equation}
The filters can be algebraic, absorbing vertex scalars at one end. Both $f_v$ and its adjoint are available.

Write $\Lambda(b)$ for the product of phases on a compatible assignment $b$, inverted at adjoints. The next construction recovers a power of this product even when a cycle trace vanishes.

\begin{lemma}[A scalar table for all assignments]\label{lem:regularcontrol}
Use the original graph, a vertex joined to its adjoint at corresponding positions, or a finite cover of either. There is an available table
\begin{equation}\label{eq:scalarprobe}
                         \Omega(b)=\Lambda(b)^B\kappa(b)
\end{equation}
on all compatible blocks, with $B>0$ depending only on $d,k$. The $\kappa(b)$ are units above all sufficiently large primes, uniformly in the graph, and belong to a finite list on bounded graphs.
\end{lemma}
\begin{proof}
First handle the unregistered pairs. Let $M\ge2$ be a common multiple of the projective return orders in Proposition~\ref{prop:finitepairs}, including inverse passages. We must arrange the copies before choosing any block labels. List the possible cycles by their positions. Fixing a position and its orientation, the starting block determines the list by Section~\ref{sec:pushcycles}. Hence at most $d$ lists use the position, each only once.

Take the least $t$ with $2^t>d$ and index copies by $(\Z/M\Z)^t$, sharing the block labels. At each position translate the copies by a vector, using the partial swaps of \eqref{eq:flatembedding}. The reverse orientation subtracts that vector. For each prime $\ell\mid M$, choose the vectors successively modulo $\ell$. A cycle whose last vector is being chosen forbids just one value, the one making its signed sum zero. There are at most $d$ forbidden values among $\ell^t>d$. Combine the choices by Chinese remaindering and lift to residues modulo $M$. Every cycle sum has order $M$, since for each prime divisor some coordinate is prime to it. A lifted cycle therefore goes around $M$ times. Its determinant-one return is scalar and its trace is a dimension times a root of unity.

On the registered edges insert Pauli letters. By Section~\ref{sec:registeredvalue} exactly $D^2/|H_c|$ choices survive and their values differ by phases of bounded order. Each such value and its conjugate are integral away from fixed primes by the finite forms. Their product $|H_c|/D$ is a unit by \eqref{eq:phaseunit}.

Take a common power $b_0$ killing those phases and the orders of all lifts. To realize the power before summing, copy the same label to $b_0$ line projectors and close their covectors in one trace. This leaves $U_s^{\otimes b_0}$ up to dimension factors since $\tr((U_s^*)^{b_0})$ is the dimension. Use identity off the registers as in Section~\ref{sec:identityline}. The surviving terms now agree and their number is a unit. Thus $B=b_0M^t$ works. On a bounded graph the finite forms give only finitely many remaining factors.
\end{proof}

Index columns by supported vertex tuples $(v,c)$ and rows by edge labels $(e,b)$. Let $P$ count positive incidences and $M$ positive minus negative ones, so $Mn=0$ balances the two ends. Write $(P^\T U)^n=U^{Pn}$ multiplicatively.

\begin{lemma}[Normalizing phases on a cover]\label{lem:valphase}
The phases factor as
\begin{equation}\label{eq:valflow}
                      \lambda=\theta\,(P^\T U)(M^\T W).
\end{equation}
Here $U,W$ are phases on individual edge blocks, with $U_e\in\mathbf T_e$ on the original graph. The $\theta_{v,c}$ are units at every place of sufficiently large residue characteristic, uniformly in graph size. For a fixed graph, including the two-vertex construction, the lists $\theta$ can be chosen from a finite set depending only on the graph and local format.
\end{lemma}
\begin{proof}
Let $T$ be the product of the connected block-scalar subtori of $\mathbf T_e$, using all block scalars on the two-vertex graph. Smith form makes the adjustable image a coordinate torus. The remaining coordinates are $\lambda^n$ for a basis of the characters with $Mn=0$ and $U^{Pn}=1$ for all $U\in T$. Products and roots on the unit circle recover $U,W$.

For such $n$ choose positive integral lists $a,a+n\in\ker M$ by rational approximation and scaling of the balanced block probabilities, or by pairing tuples with their adjoints. Both lists have the same total $h$ at every vertex since $T$ contains edge scalars. Matching blocks gives two $h$-sheeted covers.

Use one cover on $\Gamma=S_h\times S_h$, each edge multiplying on the left by its two permutations. The map $(\sigma_0,\sigma_1)\mapsto\sigma_i(j)$ pulls assignment $i$ back to $b_j^i$. As $j$ varies, each lifted edge sees all sheets with count difference $Pn$.

Positivity gives full projections for $\Omega$ in Lemma~\ref{lem:regularcontrol}. Factor $\Omega^N$ by Lemma~\ref{lem:fullclassproduct}, powering into $T$ if needed. Multiply the ratios at $b_j^1,b_j^0$ over $j$. The unaries cancel by $U^{Pn}=1$, leaving
\[
       (\lambda^n)^{BN|\Gamma|}
              =\prod_j\big(\kappa(b_j^0)/\kappa(b_j^1)\big)^N .
\]
Hence $\lambda^n$ is a unit. For bounded graphs the tori have finitely many forms by Lemma~\ref{lem:filterextension}. Fix the bases, lists and covers for these patterns. Only finitely many roots occur.
\end{proof}

Absorb $M^\T W$ by paired basis changes and $P^\T U$ at the positive ends. We obtain
\begin{equation}\label{eq:unitmodel}
     y_v=\left(\bigotimes_{i\in v}H_i\right)g_v,\quad
     g_v=\sum_{c\in R_v}\theta_{v,c}\psi_{v,c},\quad H_i\in\mathbf T_{e(i)} .
\end{equation}
The full graph gives units. Applying the same argument to a vertex and its adjoint gives a finite local list up to one phase per incidence label. Those remaining phases may be taken to be units by setting free Smith coordinates to one and using products, inverses and roots.

Block scalars commute with the tori. Thus on each total weight tuple $A$, $y_{v,A}=\eta_{v,A}g_{v,A}$ for the product $\eta_{v,A}$ of incidence scalars. The marginals are uniform by Corollary~\ref{cor:sharedeigenblocks}. Up to unitary block scalars these components are sums of sections of the finite models. Both $g_{v,A}$ and its adjoint are integral.

%% file: sec/5_flow.tex
\subsection{Surviving edge labels}\label{sec:weightflow}

Let $h_{i,a}$ be the scalar of $H_i$ on weight $a$ in \eqref{eq:unitmodel}. A supported tuple has cost
\begin{equation}\label{eq:edgecost}
                 s_v(A)=\nu(\eta_{v,A})=\sum_{i\in v}\nu(h_{i,A_i}).
\end{equation}
Paired rescaling adds a cost at one end and subtracts it at the other. We choose the costs so that deleting edge labels selects exactly the minimizing tuples.

\phantomsection\label{sec:supportfaces}
Let $T_e$ be the space of eigenvalue functions of $\mathfrak t_e$ on labels. It contains constants, separates labels and has an integral spanning set. The torus equations put $s_v$ in the sum $T_v$ of the incident spaces. A \emph{flow} assigns laws to vertex supports with equal marginals across edges. Balance gives the positive flow $p_v(A)=\|y_{v,A}\|^2/\|y_v\|^2$. A weak flow need only match expectations on $T_e$.

\begin{lemma}[Deleting edge labels]\label{lem:edgefaces}\label{lem:localfaces}
For rational $s_v\in T_v$ on a connected graph of $n$ vertices let $\kappa$ be the minimum total expected cost over weak flows. There exist rational $r_e\in T_e$ with
\[
     b_v(A)=s_v(A)+\sum_{i\in v}\epsilon_i r_{e(i)}(A_i)-\kappa/n\ge0,
\]
where $\epsilon_i$ takes the values $+1,-1$ at opposite ends. The zeros are exactly the supported tuples using surviving labels at every end. On each edge these labels form the nonempty zero set of a nonnegative rational-valued member of $T_e$. Some flow is positive precisely on the surviving tuples.
\end{lemma}
\begin{proof}
A tuple is used if some optimal weak flow gives it positive mass. Lower the costs of all unused tuples by a common small rational amount. This preserves the optimal face by comparison at the finitely many vertices of the flow polytope. Take a rational LP dual optimum and restore the costs. The dual slacks $b_v$ now vanish precisely on used tuples. Constants lie in $T_e$, so we can transfer the vertex constants along a spanning tree until each equals $\kappa/n$.

To read the zeros one label at a time, put $m_i(a)=\min_{A:A_i=a} b_v(A)$. We need $m_i\in T_{e(i)}$ and a way to write $b_v-m_i$ using only the other positions. For $Z\in T_v$, filtering each incidence by the exponential of half its summand changes the log marginal before normalization by
\begin{equation}\label{eq:walklog}
            F_i(Z)=\log\mathbb E_{p_v}[e^Z\mid A_i]\in T_{e(i)}
\end{equation}
by Corollary~\ref{cor:sharedeigenblocks}.

Write $b_v=Y_i+W$ with $W=\sum_{j\ne i}Y_j$. Under the law proportional to $p_v e^{-tW}$, conditioning on $A_i$ concentrates the mass on minimizers of $W$ as $t$ grows. Hence
\[
 m_i-Y_i=\lim_{t\to\infty}\sum_{j\ne i}DF_i(-tW)Y_j,\qquad
 DF_i(-tW)Y_j=\mathbb E_{-tW}[Y_j\mid A_i].
\]
Each derivative belongs to $T_{e(i)}$. It can also be read at $j$. On the filtered tensor the conditional mean is the action $N(Y_j)$ of Lemma~\ref{lem:pushintrinsic}. Transporting it back gives $RN(Y_j)$, in $T_{e(j)}$ by differentiating \eqref{eq:walklog} in the reverse direction. These diagonal actions agree on the support. Both spaces $T_{e(i)}$ and $\sum_{j\ne i}T_{e(j)}$ are closed, so both contain $m_i-Y_i$.

Thus $m_i$ is a rational-valued member of $T_{e(i)}$, and $b_v-m_i$ is nonnegative and depends additively on the remaining positions. Repeat on the remainder to express $b_v$ as a sum of nonnegative one-position costs. Each summand vanishes on every used label at its position. Thus a supported tuple is used exactly when all its labels are used.

It remains to match the full edge marginals. Average optimal weak flows to get a law $q$ positive on all used tuples. First work with the positive weak flow $q^\epsilon=(1-\epsilon)q+\epsilon p$. At each vertex minimize
\[
         \sum_A \left(p_v(A)e^{Z(A)}-q_v^\epsilon(A)Z(A)\right)
         \qquad (Z\in T_v).
\]
Each summand tends to infinity in both directions. At the minimum $r_v=p_v e^Z$ has the prescribed $T_v$-moments by differentiation, including total mass one. On edge $e$, both marginals $u,w$ have the form $p_e e^Y$ for $Y\in T_e$ by \eqref{eq:walklog}. Their moments agree, so
\[
         \sum_a(u_a-w_a)\log(u_a/w_a)=0 .
\]
Every term is nonnegative, hence $u=w$.

Take a limit along $\epsilon\downarrow0$. The mean slack tends to zero, excluding all unused tuples. Every used tuple survives, since $\sum_A q_v^\epsilon(A)Z(A)=\sum_A r_v(A)\log(r_v(A)/p_v(A))$ is nonnegative by $x\log x\ge x-1$, while each $Z(A)\le-\log p_v(A)$. A term with positive limiting weight therefore cannot tend to $-\infty$. Thus we have the required flow. In particular the two ends use the same labels, precisely the zeros of $m_i$.
\end{proof}

\phantomsection\label{sec:weightsync}
Call a tuple \emph{semistable} if its orbit closure excludes zero.

\begin{prop}[Separating the weight spaces]\label{prop:weightclosed}
Over an algebraically closed field of characteristic zero or $p>d$, let $y$ use the weight labels above, possibly restricted on each edge, with support contained in the original support and admitting a positive flow. Put
\[
   G=\prod_e\GL(X_e),\quad L=\prod_{e,a}\GL(X_{e,a}),\quad
   L_0=\prod_{e,a}\SL(X_{e,a})
\]
with dual actions opposite. Then $Gy$ is closed exactly when $Ly$ is closed. If each supported component is semistable under independent special linear groups at its positions, then $y$ is $G$-semistable and closedness of $L_0y$ implies closedness of $Gy$.
\end{prop}
\begin{proof}
Choose a positive rational flow on the original supports. Center the terms of \eqref{eq:sharedannihilator} at their means. These sum to zero, so the solutions still project onto every centered $T_e$ by Proposition~\ref{prop:sharedcartans}, trivially at unary vertices.

Choose $r=d-1$ generic rational solutions per vertex. Their columns at end $i$ form a matrix $B_i$ spanning the centered space, since rank loss at any end is a proper determinantal condition. Clear denominators and reduce modulo a large prime $\ell$ retaining ranks and distinct rows. In characteristic $p$ choose $\ell$ primitive modulo $p$ by Dirichlet's theorem. Then $|\Gamma|$ for $\Gamma=\GL_r(\FF_\ell)$ is prime to $p$ since $r<p-1$.

Opposite matrices have the same column space. Choose $C_e\in\Gamma$ with $B_jC_e=-B_i$. Match sheet $g$ to $C_e g$. Columns of $B_i g$ give exponents of a primitive $\ell$th root, cancelling across edges and summing to zero on supported tuples. They distinguish labels even after restriction.

Inside the cover group $\widetilde G\rtimes\Gamma$ take right translations alone, then together with these diagonal symmetries. Both fix the lift and have invertible orders since right translation recombines columns. Their connected centralizers are diagonal copies of $G$ and $L$. Translations force identical changes on all sheets and the columns force weight preservation. Either centralizer tests closedness of the lifted orbit \cite[Proposition~4.1 and Section~2.4]{BGMorbit}. Indeed the subgroups are linearly reductive, hence completely reducible in the ambient group and any reductive stabilizer. Closed orbits have reductive stabilizers and finite index permits passage to connected centralizers.

Repeating the tables identifies the original orbits with these centralizer orbits, also throughout $\zar{Ly}$. A nonzero closed $L$-orbit there gives a nonzero closed $G$-orbit in $\zar{Gy}$, excluding zero by uniqueness.

After powering, a cocharacter of $L$ splits into a central part and one in $L_0$. For a limit, negative central weight would force the $L_0$ part to send a supported component to zero. Thus all weights are nonnegative. Their positive flow average vanishes by edge cancellation, so all are zero. Every limit comes from $L_0$ and keeps each block nonzero. Apply Hilbert--Mumford.
\end{proof}

For zero extensions centralize the torus scaling each unused complement. The extra general linear factors act trivially, preserving both tests.

%% file: sec/5_flags.tex
\subsection{Splitting the weight spaces}\label{sec:wholespec}\label{sec:finiteflags}

Several position weights can give the same total edge weight. We must split flags that mix these choices before applying Proposition~\ref{prop:weightclosed}.

In a final block $X=\bigotimes_r X_r$ of Proposition~\ref{prop:finitepairs}, let $Q_{r,s}$ project onto weight $s$ of $X_r$ and $E_r$ onto its matrix algebra for the trace pairing. A \emph{fine component} fixes all individual weights. Registered positions have only one. Degree means the largest flag level containing a vector. A splitting is an adapted direct sum. It fixes a tensor when the corresponding rescaling does. Duals are reductions of the original covectors.

\begin{theorem}[Splitting the position flags]\label{th:finiteflags}
Over $\ol{\FF}_p$ give each final block an integral-weight flag, dual across the edge. Suppose $Q_{r,s}$ and $E_r$ preserve the induced filtrations and every nonzero fine component and its dual have nonnegative degree. Outside a fixed finite set of primes the flags admit simultaneous splittings fixing the projections and the fine components. Arbitrary nonzero scalar multiples of the components and duals are allowed.
\end{theorem}
\begin{proof}
Split off $U=X_r$ from $X=U\otimes V$. Apply $(\dim V)E_r$ to one leg of the full swap as in \eqref{eq:flatembedding}. This filtered involution exchanges just the $U$ factors. For fixed nonzero $u,v$ it identifies
\[
       X\otimes(u\otimes v)\ \longrightarrow\
                (u\otimes V)\otimes(U\otimes v).
\]
The left flag is shifted by $\deg(u\otimes v)$ and the right is a product since adapted subspace bases extend. Absorb the shift in one factor and repeat. The $Q_{r,s}$ split each factor flag by weight. The same proof splits a lattice when $E_r$ is integral. Take $u\otimes v$ primitive and intersect both sides with the tensor square of the lattice. Subspace intersections are direct summands over the valuation ring.

A fine component factors into pairs and an unpaired tensor. Its pairing with its dual stays nonzero by the finite forms. Degrees add under products and a nonzero pairing forces degree sum at most zero. Thus total degree is zero and corresponding factors have opposite degrees.

The unpaired part has uniform one- and two-position marginals by Section~\ref{sec:registeredvalue}. Its leading tensor $h$ and leading dual retain these identities. Indeed the two shifts cancel, so contracting first and taking the limit gives the same scalar identity. Normalize the leading tensors to pair to one. If a flag varies, subtract the first weight at each position and divide all differences by their common gcd over $\Z$. For the resulting diagonal matrices $D_j$ homogeneity gives $\sum_j(D_j)_j h=b h$. Contract with the leading dual off $i$. Uniformity gives
\[
                   D_i+\sum_{j\ne i}\frac{\tr D_j}{d_j}I=bI .
\]
Every $D_i$ is scalar modulo $p$ with first entry zero, contradicting the gcd choice. Thus these flags are constant.

Each pair was proportional to a unitary, so its dual gives the inverse up to scale. Opposite degrees transport flags up to a shift. Constant flags propagate to all registered positions. Elsewhere loops have zero shift and bounded projective group order by Proposition~\ref{prop:finitepairs}, also on preserved weights. Average projections onto flag steps over this group. Its order is invertible and scalars cancel. Transport the complements along pairs, independently of path by loop invariance. All factors are homogeneous with degrees summing to zero.
\end{proof}

\phantomsection\label{sec:weightflags}
We now start from a flag on each total weight space. To use Theorem~\ref{th:finiteflags} we must show that the splitting procedure of Section~\ref{sec:pushintrinsic} gives the same projections after reduction and that each of them preserves the flag.

\begin{theorem}[Closedness on total weights]\label{th:weightflags}
Outside a fixed finite set of residue characteristics the reduced components $g_{v,\mathbf a}$ on total weights have closed orbit over $\ol{\FF}_p$ under $L_0=\prod_{e,a}\SL(V_{e,a})$. The block and factor projections of Section~\ref{sec:pushintrinsic} are integral and recoverable from the reduced tensors alone.
\end{theorem}
\begin{proof}
Give each total weight space a trace-zero flag admitting a limit. By \eqref{eq:unitmodel} and the two-vertex case of Lemma~\ref{lem:valphase}, each nonzero component comes from a finite list up to integral unitary block scalars preserving weights. For a listed $u$, uniform marginals give minimum norm under independent special linear groups. Theorem~\ref{th:fixer} supplies an algebraic equivariant polynomial $P$ with $P(u)=u^*$. Outside finitely many primes, equivariance on elementary matrices and $P(u)(u)\ne0$ persist. This proves semistability and gives a limit for the dual since $\lambda(t)u^*=P(\lambda(t)u)$. Unitary changes carry the dual contragrediently.

We prove both assertions at each split. Contractions and trace transposes preserve integrality and the induced filtrations. The only inverses needed are inverses on supports. For a diagonalizable $D$ whose nonzero eigenvalues belong to a fixed list $\Lambda$ of units put
\[
           h(x)=1-\prod_{\lambda\in\Lambda}(1-x/\lambda),
                 \qquad q(x)=h(x)^2/x .
\]
These are integral polynomials vanishing at zero. At $\lambda\in\Lambda$ they take values $1$ and $1/\lambda$. Thus $h(D)$ and $q(D)$ give the support projection and the required inverse by the same formulas before and after reduction.

The positive-return argument of Proposition~\ref{prop:finitepairs} gives the same splits for $y$ and $g$ in characteristic zero. Final block scalars fix earlier block projections, which are sums of final ones. They conjugate earlier factor algebras, recomputed after each direct sum.

Distinct final tuples are orthogonal and each has norm one. Thus a restriction pairs with its dual to the number of contributing tuples. This bounded count tests zero and permits normalization. By the two-vertex case of Lemma~\ref{lem:valphase} the restriction comes from a finite list up to one unitary per incidence. Its physical marginal spectra therefore lie in a finite list. For a marginal $D$ with signature matrix $H$, the identity $h(D)H=H$ survives reduction. Since $h(0)=0$ and $D$ factors through $H$, we have
\[
             \im H\ \subseteq\ \im h(D)\ \subseteq\ \im D\ \subseteq\ \im H .
\]
Thus the reduced column spaces recover exactly the same summands. Integral idempotents keep rank since image and kernel split the lattice.

Once supports are full, the physical marginals are products, so summing eigenvalues over the other factors gives the individual spectra. To adjoin a position use \eqref{eq:kmsform}. In one matched block the two marginal spectra are $p_b\eta_j\beta_s$ and $p_b\eta_j\gamma_t$. Each nonzero joint eigenvalue is
\[
 p_b\beta_s\gamma_t
   =\frac{(\sum_j p_b\eta_j\beta_s)(\sum_j p_b\eta_j\gamma_t)}
           {\sum_{j,s'}p_b\eta_j\beta_{s'}} .
\]
Only boundedly many groupings and adjunctions occur at one vertex. The same sums give the spectrum of $Q^\circ(I)$ in Lemma~\ref{lem:pushintrinsic}. This supplies $\Lambda$ at every step, independently of the graph size.

Thus $R,N$ and the trace projections $E_Y,E_Z$ there are integral and filtered. At internal positions previous swaps already split the lattice and flag. The identities
\begin{equation}\label{eq:recoveridentities}
             E_Y R=R,\qquad (E_Y(A))_X f=(N(E_Y(A)))_Y f
\end{equation}
give after reduction
\[
      \im E_Y\subseteq\mathcal T_f(X:Y)\subseteq\im R\subseteq\im E_Y .
\]
The outer inclusions are the second and first identities. For the middle one contract $A_Xf=B_Yf$ with the reduced dual to get $A=R(B)$ since $\rho_X$ is invertible. Transport therefore determines the image and trace symmetry the kernel.

The product $E_YE_Z$ projects onto the common center. Its primitive identities, sums of final block projections, remain a basis by rank preservation. For a strictly flag-raising map $B$, the projection $E_YE_Z(B)$ still raises the flag. It is nilpotent and lies in a diagonal algebra, hence vanishes. Thus each block identity $P$ satisfies $\tr(PB)=\tr(P E_YE_Z(B))=0$. In a flag basis, taking matrix units for $B$ says precisely that $P$ preserves the flag.

On each block the partial swap from $E_Y$ is integral and filtered. Theorem~\ref{th:finiteflags} gives product bases for the lattice and flag. Now $E_Y,E_Z$ reduce to normalized partial traces onto opposite full matrix factors with denominators at most $d$. They remain mutual commutants, excluding new central splits. This completes the induction.

Finally fix vectors of total weight $\beta$ in the other factors. The total projection at $\alpha+\beta$ restricts to the individual projection at $\alpha$ with only a flag shift. Hence $Q_{r,s}$ preserves flags. Projecting gives nonnegative degrees for fine components and duals. Theorem~\ref{th:finiteflags} splits the flags fixing these components. The resulting cocharacter $\lambda$ lies in $L_0$ by trace zero and fixes the tuple $g$ of components. The original splitting gives $u\lambda u^{-1}$ with $u$ acting trivially on each graded space. Hence $u\in L_0$ and $\lambda(t)u^{-1}\lambda(t)^{-1}\to I$, since each off-diagonal term raises the level. Thus
\[
                \lim_{t\to0} u\lambda(t)u^{-1}g=ug\in L_0g .
\]
Hilbert--Mumford gives closedness.
\end{proof}

%% file: sec/5_descent.tex
\subsection{Recovery from the input signatures}\label{sec:smithcompare}

\begin{lemma}[Opposite limits]\label{lem:smithlimit}
Let $x$ be integral at a finite place of a number field. Suppose $y$ is an integral representative of the closed orbit in its geometric orbit closure, allowing a finite extension. Then the orbit closures of $\bar x,\bar y$ contain the same closed orbit.
\end{lemma}
\begin{proof}
By affine Hilbert--Mumford \cite[Theorem~2.12]{BGMorbit} a cocharacter limit followed by a group element gives $y$. Substitute a high power of a uniformizer $\pi$ to obtain $gx\equiv y$.

By Smith form write $g=k_1\diag(\pi^{b_j})k_2$ on each edge with $k_i$ integral invertible. Corresponding entries of $k_2x,k_1^{-1}gx$ are $a,\pi^w a$ for signed weight $w$. Both are integral. At $w<0$ the first reduces to zero, at $w>0$ the second does, and at zero they agree. Hence opposite weights $b,-b$ give a common limit after reduction. The closed orbit is unique.
\end{proof}

\begin{theorem}[Integral descent]\label{th:integraldescent}
Fix dimension and arity bounds $d,k$. Outside finitely many rational primes depending only on $d,k$, let $x$ be an algebraic tuple on a connected directed base with at least one edge, integral at a chosen place above the prime. Suppose its minimum-norm representative passes the ordinary test with adjoints. Over the algebraic closure of the residue field the closed representative is zero or, up to paired basis changes, the reduction of
\begin{equation}\label{eq:normalizedmodel}
           w_v=\left(\bigotimes_{i\in v}U_i\right)g_v,\qquad U_i\in\mathbf T_{e(i)}
\end{equation}
on possibly smaller edge spaces, extended by zero. The $g_v$ have the forms of Theorem~\ref{th:weightflags} for a passing balanced system there. Each $U_i$ and its inverse are integral.
\end{theorem}
\begin{proof}
Induct on the sum of the edge dimensions. A zero balanced representative gives zero by Lemma~\ref{lem:smithlimit}. Otherwise use \eqref{eq:unitmodel} on active spaces. In a finite extension choose a common root of $p$ and write $h_{i,a}=p^{\nu(h_{i,a})}u_{i,a}$. The units give $U_i$ in the same torus by its monomial equations.

Apply Lemma~\ref{lem:edgefaces} to \eqref{eq:edgecost}. Rescaling opposite ends by $p^{\pm r_e(a)}$ gives a closed representative
\[
         y'_{v,A}=p^{\tau+b_v(A)}\left(\prod_{i\in v}u_{i,A_i}\right)g_{v,A},
              \qquad \tau=\kappa/n,\quad b_v(A)\ge0 .
\]
Reducing $p^{-\tau}y'$ keeps precisely the surviving labels. Their components are semistable by Theorem~\ref{th:weightflags}. The positive flow gives semistability of the tuple by Proposition~\ref{prop:weightclosed}, including after zero extension.

If $\tau<0$, the tuple $p^{-\tau}x$ reduces to zero while its closed representative $p^{-\tau}y'$ reduces to a semistable tuple, contradicting Lemma~\ref{lem:smithlimit}. If $\tau>0$, the representative $y'$ reduces to zero and the same lemma finishes the proof. It remains to treat $\tau=0$.

If all labels survive, the units commute with $L_0$, so Theorem~\ref{th:weightflags} and Proposition~\ref{prop:weightclosed} give closedness. Otherwise restrict \eqref{eq:normalizedmodel} to the surviving spaces. Their projections are torus limits by Lemma~\ref{lem:edgefaces}. Inserting them on each wire embeds every restricted diagram with adjoints in the original cone. Thus the restriction passes the ordinary test and so does its balanced representative by Lemma~\ref{lem:ordinarybalance}. Some edge has lost dimension. Apply induction and restore zero complements by Proposition~\ref{prop:weightclosed}.
\end{proof}

For an effective prime bound enumerate the torus equations of Lemma~\ref{lem:filterextension} and bounded groups of Proposition~\ref{prop:finitepairs}. Characters are sums of at most $d$ roots of bounded order. Real quantifier elimination realizes the unitary types, including weight stabilizers. Transport by coset representatives, list registered densities by Pauli expectations and take coordinate sections and two-vertex phases. For each nonzero $u$ with uniform marginals on the indicated spaces, find $P(u)=u^*$ as in Theorem~\ref{th:weightflags} by comparing coefficients on elementary subgroups in increasing degree. Norm minimality ensures termination. Exclude primes at most $d$ and those dividing norms of denominators, nonzero pairings, spectral values, required minors and bounded integers. This list covers restrictions since roots of units stay units.

\phantomsection\label{sec:intrinsicfinite}
By Corollary~\ref{cor:weakstrong} and Theorem~\ref{th:integraldescent}, the nonzero $z$ computed in Theorem~\ref{th:flaglp} satisfies on its active spaces
\begin{equation}\label{eq:recovermodel}
        z_v=\left(\bigotimes_{i\in v}C_{e(i)}^{[i]}\right)\bar w_v,\qquad
              C_e^{[i]}=C_e\ \text{or}\ C_e^{-\T}
\end{equation}
over $\bar K$. The $C_e$ cancel across edges. The $U_i$ in $w$ may differ at the two ends.

\begin{prop}[Recovery from the residue tables]\label{prop:intrinsicfinite}
For all sufficiently large residue characteristics, the calculations of Sections~\ref{sec:pushintrinsic} and~\ref{sec:wholealg} on $z$ recover the physical blocks, matrix factors, Pauli lines and prefix labels of $\bar w$ in \eqref{eq:recovermodel}. Their label tests, including the residue trace test, are supports of reductions of integral classical tables. A single bounded-degree extension of $K$ suffices. The time is polynomial in the graph size and $|K|$.
\end{prop}
\begin{proof}
Choose column bases $I_+,I_-$ of the opposite signature matrices. Their images pair perfectly by \eqref{eq:recovermodel} and Theorem~\ref{th:weightflags}. Replace $I_-$ by $I_-(I_-^\T I_+)^{-\T}$ for dual bases. Scan all tuples in incidence and position order, restarting after each direct sum. Theorem~\ref{th:weightflags} uses only column spaces and $A_Xf=B_Yf$. Since the $U_i$ preserve block projections and normalize factor algebras, these equations recover the splits from $z$.

On a final block scale each factor of $U_i$ to minimum entry valuation zero. Their tensor product has a unit entry, so the remaining scalar is integral. Invertibility after reduction makes this scalar a unit and each factor invertible. Ranks identify pure pairs. A minimal dependence for an unpaired position contains no separate pair. Thus only registered factors with scalar filters enter $B=\bigoplus_s\C(P_s\otimes R_s)$ in Section~\ref{sec:kmspaths}. The finite forms preserve the minors and independence. Solve the same linear equations and propagate the lines by duality and conjugation. Local block and word tests lift using $g$ and its dual, without reducing $U_i^*$.

Store each prefix by its endpoint blocks and its matrix $\Lambda$. Start with the identity, compose \eqref{eq:pushchannel} for every permitted next tuple, and merge equal records. The maps are normalized traces or conjugations by integral invertible matrices. The trace pairing in Section~\ref{sec:pushcycles} is diagonal on distinct maps with entries $a^2$ or $b/a$, units for $p>d$. Thus reduction preserves exactly the same identifications. For endpoint blocks of dimensions $a,b$ there are at most $a^2b^2$ lines. Summing over the blocks gives at most $d^4$ records at each step.

For a return label $q$ put $C_q=\Tr_1\Lambda_q$. By the closing formula in Section~\ref{sec:pushcycles}, $\bar C_q$ is zero or invertible. The algorithm tests it directly. To justify the test, take a finite field $K'$ containing all entries of the $\bar C_q$ and put $m=\prod_{a=1}^d|\GL_a(K')|$. Then
\[
             \overline{(\tr C_q^m)^{p-1}}=\one[\bar C_q\ne0].
\]
Indeed the $m$th power of an invertible return is the identity, whose trace is in $\FF_p^\times$ since $p>d$. The table on the left lifts by chaining, closing and copying the label. The algorithm need not construct $K'$ or compute $m$.

Write $m(s)=\operatorname{lcm}(1,\ldots,s)$. One extension of degree $m(d^2)$ suffices. Frobenius respects the ordered splits. For a block of orbit length $t$ with a factor of dimension $a$ we have $ta\le d$. The $t$-th Frobenius power fixes the factor algebra $\A$ as a subspace, so its reduced row echelon basis is over the degree-$t$ field. At a registered position let $L$ be the order of the permutation of the $a^2$ Pauli lines induced by the $t$-th Frobenius power. For a line of order $h$, Lemma~\ref{lem:pairedframes} gives $h\mid a$ and a primitive $h$-th root among the commutators. Thus Frobenius to the power $tL$ fixes the $h$-th roots of unity and permutes the $h$ lifts with $P^h=I$ by a common scalar. They are all defined in degree $tLa$.

To see that $tLa\mid m(d^2)$, fix a prime $\ell$ and write $a=\ell^f b$, $\ell\nmid b$. On the prime-to-$\ell$ part of the line group the $\ell$-part of the permutation order is at most $b^2$ by cycle lengths. On the $\ell$-part $E$ it is at most $\ell^f$. Indeed, for $f>0$ let $E$ have $u$ cyclic pairs and exponent $\ell^e$. An automorphism of $\ell$-power order is unipotent on $E/\ell E$, of dimension $2u\le\ell^u$. Its $\ell^u$-th power is the identity modulo $\ell E$. Each further $\ell$-th power gains one level by the binomial formula, and $u+e-1\le f$. Thus the $\ell$-part of $tLa$ is at most $t\ell^f\max(b^2,\ell^f)\le d^2$.

The spectrum of $P$ consists of all $h$-th roots with equal multiplicities by conjugation. Thus $\det P=\pm1$ and determinant-one lifts are available too, since $\varphi(2a)\le a$.

For matrix units take $B\in\A$ with $\det(\tr B^{i+j})_{0\le i,j<a}\ne0$. Over the algebraic closure $B$ acts as $B_0\otimes I_b$, so this determinant is $b^a$ times the squared Vandermonde of the $a$ eigenvalues of $B_0$. For $p>d^2$ this is a nonzero polynomial of degree $a(a-1)<p$, so a grid of $a(a-1)+1$ base elements per coordinate suffices. The $a$ distinct eigenvalues have relative degrees at most $a$, so all spectral idempotents $E_i$ lie in our extension. Choose nonzero $X_i\in E_i\A E_1$ and $Y_i\in E_1\A E_i$ with $Y_iX_i=E_1$. Each acts between two copies of the same multiplicity space by a scalar, so $X_iY_j$ give matrix units.

Use one choice of matrix units at the two ends of each edge, with dual bases opposite. Changing an inclusion and projection $U,V$ to $UB,B^{-1}V$ preserves $UV$. Rescaling $P_s$ rescales $P_s^{-\T}$ inversely. Both cancellations hold also on loops.
\end{proof}

%% file: sec/6_evaluation.tex
\section{Summation over the edge blocks}\label{sec:sumproof}

Write the block choice as $c=(x,a)$. To sum out the last edge, choose $a_v$ with $v(a_v)\ne0$ for each nonzero row direction $v$. If $F(x,\cdot)$ has direction $v$, then
\begin{equation}\label{eq:rowstep}
          \sum_a F(x,a)=F(x,a_v)\,\frac{\sum_a v(a)}{v(a_v)} .
\end{equation}
Store the position and multiplier once per direction. Discard directions with zero sum. Each new entry costs one old entry once we know its direction. We must find these directions without listing the rows.

\subsection{Row directions and pinning}\label{sec:wholeclassical}\label{sec:residueclass}

Work on a nonzero balanced base passing the rank condition. Bars denote reduction above $p$. Each label set, or \emph{sort}, has size at most $b<p$. Rectangularity means that row supports are identical or disjoint. A Mal'tsev operation satisfies $m(a,b,b)=m(b,b,a)=a$. Operations, one per sort, preserve a relation if they send any three rows coordinatewise to another row.

\begin{lemma}[Supports and row directions]\label{lem:residualpp}\label{lem:weightedclass}\label{lem:residualrows}
For a finite family of available integral classical tables, the supports after reduction admit common Mal'tsev operations. All relations obtained by equality, conjunction and existential quantification are rectangular across every split and have available indicators in characteristic zero.

For a table $M(x,z)$ with $m\le b$ choices of $z$, reduction preserves and reflects proportionality among rows that survive. There are at most $m$ nonzero directions. Equality of directions on surviving rows has an available integral indicator.
\end{lemma}
\begin{proof}
For an integral table $M$, copying gives all positive entrywise powers. Any polynomial vanishing on them gives $\sum_{\lambda\ne0}c_\lambda\lambda^j=0$ for $j\ge1$, grouping its monomials by their values on $M$. Vandermonde inversion gives $c_\lambda=0$ for each $\lambda$. Every multiplicative map on the monoid of integral elements fixing zero and one preserves those monomial equalities, hence availability.

In particular, replace every nonunit by zero and leave units unchanged. Call the result $M_0$. Taking its support gives the indicator of the reduced support. Copying gives equality and conjunction. To quantify existentially, count witnesses in characteristic zero and take support again. Lemma~\ref{lem:wholeclass} gives rectangularity across every split.

For common operations put a variable at each entry of each operation table and impose preservation on every triple of tuples \cite{DRrect}. Project onto the lists $m(a,b,b)$ and $m(b,b,a)$ for all pairs in all sorts. Writing $U=(a)_{a,b}$ and $V=(b)_{a,b}$, the coordinate projections give $(U,V),(V,V),(V,U)$. Rectangularity supplies $(U,U)$.

It remains to check which rows agree up to scale. Proportional surviving rows have a unit ratio. For two nonproportional rows $a,b$ we can suppose their supports coincide. The multiplicative substitution $u\mapsto u\,2^{j\nu(u)}$ on nonzero entries fixes all cross ratios, which are roots of unity by Lemma~\ref{lem:wholeclass}. Thus the rows stay nonproportional and hence orthogonal. Writing $b_z^*$ for complex conjugation, we get for $0\le j<m$
\[
          \sum_z a_z b_z^*\,
               \bigl(2^{\nu(a_z)+\nu(b_z)}\bigr)^j=0
\]
on their common support. Grouping equal bases again, the coefficient at base one vanishes. These are exactly the columns where both entries are units. Thus distinct surviving directions are still orthogonal in $M_0$.

There are at most $m$ such directions and the support of $M_0M_0^*$ tests their equality. Distinct directions of $M_0$ have disjoint supports or a nontrivial cross ratio of order dividing $\operatorname{lcm}(1,\ldots,m)$. In the latter case the four entries are units and $p>m$ preserves the order. This proves the assertion over $K$.
\end{proof}

\phantomsection\label{sec:implicitcsp}\label{sec:certifiedtransitions}

A \emph{pin} fixes a coordinate. A pinning query asks whether given pins extend to a row. Two rows agreeing before $i$ with letters $a,b$ at $i$ witness a \emph{fork} $(i,a,b)$. Its \emph{transition} acts by unary maps, preserves the relation, fixes earlier coordinates pointwise and sends $a$ to $b$ at $i$. A \emph{compact witness} records emptiness or supplies rows for every letter and fork that occurs.

\begin{lemma}[Pinning with unknown operations]\label{lem:unknownmal}\label{lem:compilemal}
Fix a bound $d$ on sort sizes. Suppose each constraint has a pinning oracle and the relations admit common Mal'tsev operations, possibly unknown. In polynomial time with polynomially many queries we can find a compact witness of the solution relation and, if nonempty, a seed row and transitions for all forks. This transition representation answers further pins in polynomial time on its own. The input counts all constraint positions. Arity and the number of sorts may grow.
\end{lemma}
\begin{proof}
For known operations see \cite[Section~3]{Kalampakas}. We need only unary maps on the given alphabets. We first learn them from sample rows, then certify them for arbitrary pins.

Let $S$ be the solution relation on $n$ coordinates. Empty scopes are tested directly. Witnesses $u,v$ for a fork give a transition $m(-,u,v)$. From any row we can reach any other by correcting the first difference, one coordinate at a time. In particular nested nonempty invariant relations with the same forks coincide. Start in the smaller relation and use its witnesses to reach a prescribed row of the larger one. By rectangularity the forks at each coordinate form an equivalence, counting unused letters as singletons. Thus a descending chain of nonempty invariant relations has at most $n(d-1)$ strict steps, since each step splits a class \cite{BulatovDalmau}.

We use one search both for pinning and for checking trial maps. Suppose the rows above any two prefixes of the same length have identical or disjoint sets of colours. Above a fixed prefix store one row per colour, starting with a single extension. From each stored row try every later transition. The search of Cai and Chen \cite[Figures 2--4 and Lemma~28]{CC} finds every colour. Indeed, for a missing colour take a longest prefix of a stored row admitting it. Correct the next letter towards an extension of that colour. The resulting row and the row stored for its colour agree in colour, so their longer prefixes admit the same colours, a contradiction.

To pin $x_\ell=s$, colour a row by $(x_\ell,x_j)$ for each $j$. Rectangularity gives the prefix property. The first search finds a pinned seed or certifies emptiness. For each colour $(s,a)$ found, start at its witness and search again fixing its prefix before $j$. The colours $(s,b)$ now give exactly the pinned forks $a\to b$ at $j$. Indeed the pinned relation is rectangular, so any witness with letter $a$ works. The path to $(s,b)$ composes fewer than $d^2$ moves. Since each move acts coordinatewise, this path fixes the prefix pointwise, sends $a$ to $b$ at $j$ and returns $s$ to $s$ at $\ell$. Thus the composite works on every pinned row. Store its unary tables and the list of moves.

\emph{Finding transitions.} Prove pinning by induction on $d$, starting with singletons. Separate all occurrences, keeping isolated variables, so pins can be tested constraint by constraint. Restore one equality at a time. Trying all common letters with the preceding oracle gives a temporary oracle for the new relation $S$. To avoid multiplying costs we use it only to build and repair trial transitions.

Successive pins find a seed, witnesses for each occurring letter and all forks, or detect emptiness. To test agreement on a set $B$ outside $i$, take any row with $a$ at $i$ and ask for its values on $B$ together with $b$ at $i$. Rectangularity makes this test independent of the first row. For a nontrivial fork enlarge the prefix before $i$ greedily to a maximal such $B$, with witnesses $u,v$.

Let $X$ contain the seed and the letter witnesses. On the occurring letters $D_j$ consider the relation on at most $nd$ entries
\[
 E_X=\{(h_j:D_j\to D_j)_j : h(x)\in S\text{ for all }x\in X\}.
\]
For our fork require $h$ to fix $B$ pointwise and try all $h_i=\gamma$ with $\gamma(a)=b$. At least one choice works by $m(-,u,v)$.

For each $x\in X$ the constraint $h(x)\in S$ now has pins $(x_B,\gamma(x_i))$ on $B,i$. At a remaining coordinate $j$, the fibres over $(u_B,a)$ and $(u_B,b)$ are disjoint, since an intersection would let us add $j$ to $B$. Both are nonempty. All fibres are identical or disjoint, so every one has size less than $d$. For each unknown $h_j(c)$ the samples with $x_j=c$ must give the same nonempty fibre. Reject $\gamma$ on failure. Otherwise this fibre is its new domain. It is invariant under the operation, being a projection after pins. Each constraint already enforces its own fibres, so the temporary oracle answers its pins. Induction on the smaller domains supplies a trial map or rejects $\gamma$.

For trial maps, check every row produced by the colour searches, even when its colour is already known. Use the original constraints, the equalities restored so far and the current pins. If all checks succeed, the longest-prefix argument proves coverage, since it uses only the moves tried on stored rows. Thus the next search has a seed and a move for every required fork. Preservation on untested rows is unnecessary at this stage.

If a composite fails, replay its factors until a step leaves the preceding relation. Such a step exists since the composite respects the last pin. Descend into that step alone, using at most $d^2$ tests per pin. This finds a trial map sending some $x\in S$ outside $S$. Add $x$ to $X$ and rebuild.

Each failure strictly shrinks $E_X$, which contains the identity and is invariant since its constraints are copies of $S$. Keep $X$ across queries. Thus each equality causes at most $nd(d-1)$ repairs in total. By induction, the initial list and all repairs together make polynomially many calls to the preceding stage, independently of how many queries arrive. Checking a row uses only the original constraints. Thus adding an equality adds a polynomial cost. This proves pinning at bound $d$.

\emph{Certification.} It remains to return transitions valid on every row. Use the pinning algorithm just proved on $E_X$, with one copy of the original constraints for each sample. Obtain a compact witness $W$ for $E_X$ and choose one $g\in E_X$ per fork of $S$ by pinning the earlier maps to the identity and $g_i(a)=b$. Test
\[
                     h(g(x))\in S\qquad(h\in W,\ g\text{ chosen},\ x\in X).
\]
On failure add only $g(x)$ to $X$. This is a row of $S$ and excludes $h$, so the same bound on repairs applies.

For each chosen $g$, success gives $W\subseteq E_{X\cup g(X)}\subseteq E_X$. Since $W$ witnesses all forks of $E_X$, the two invariant relations coincide. Thus $h\circ g\in E_X$ for every $h\in E_X$. Starting with the identity, all compositions therefore send the seed into $S$. Correcting first differences reaches every row, and one further step proves that each $g$ preserves $S$.
\end{proof}

\begin{prop}[Eliminating a block label]\label{prop:residuealgorithm}
Under Lemma~\ref{lem:residualpp}, suppose we can query an entry of the reduced table and answer pins on its support. For fixed $b$ we can sum out any sequence of labels in polynomially many field operations and queries. After each step we have an entry oracle and a transition representation of the new support.
\end{prop}
\begin{proof}
Let $\delta(x)$ be the direction of the nonzero row at $x$. Apply Lemma~\ref{lem:residualpp} jointly to the support, the indicator of equal directions and the support of the partial sum. To apply an operation to three directions, choose representative rows, operate on their indices and read the resulting direction. Preservation of equality makes the choice immaterial. Thus the graph $(x,\delta(x))$ is invariant, both before and after discarding zero-sum directions.

Compile the old support once by Lemma~\ref{lem:compilemal}. For a query impose its pins on $x$, leaving the summation coordinate free. Colour each remaining row $(x,z)$ by $\delta(x)$. Its graph is invariant, so the prefix property holds. Starting at the new seed, apply all the restricted transitions to one representative of each colour found. The colour search in Lemma~\ref{lem:compilemal} finds every possible direction. Test the requested colour and discard zero sums. For $n$ coordinates this takes $O_b(n)$ old entry queries, since there are at most $b$ representatives and each colour costs at most $b$ entries. No further completion queries are needed. An unpinned search gives all multipliers in \eqref{eq:rowstep}.

Apply Lemma~\ref{lem:compilemal} to the surviving graph, with colour last. Dropping the colour now gives transitions on the new support. To evaluate at $x$, correct the seed towards $x$ while carrying its colour. A missing fork means zero. Otherwise the final colour is unique and \eqref{eq:rowstep} uses one old entry. Thus each level answers pins independently and evaluation follows one chain of earlier entries. Building the next level uses polynomially many such calls.
\end{proof}

\subsection{Evaluation over a finite field}\label{sec:wholevalue}\label{sec:goodeval}\label{sec:wholecrt}

\begin{lemma}[Testing a Pauli character]\label{lem:chargens}
Under Section~\ref{sec:registeredvalue} and Lemma~\ref{lem:residualpp}, let $p>d$ and let $R(c)$ have an available indicator on compatible blocks. Given polynomial-time evaluation of $A(c,s)$ and pinning for $R(c)\land s\in H_c$, we can answer pins on $R(c)\land A(c,-)|_{H_c}=1$ in polynomial time.
\end{lemma}
\begin{proof}
Sum $\one[R(c)]A(c,s)$ over $s$ by Proposition~\ref{prop:residuealgorithm}. Identity letters test $R$, and nonzero values are roots of unity. By \eqref{eq:phaseunit} the sum on $R$ is $|H_c|$ for a trivial character and zero otherwise. Since $|H_c|\mid D^2$ and $p>d$, the new support gives the test.
\end{proof}

\begin{prop}[Uniform evaluation at a good prime]\label{prop:goodresidue}
For fixed dimension and arity bounds $d,k$ there are a threshold $p_0(d,k)$ and a deterministic algorithm $A_{d,k}$ with the following property. Given the arithmetic tables of a finite field $K$ of characteristic $p>p_0(d,k)$, a connected base of size $n$ and its ordered signatures $\bar x$, it computes their Holant value in time $(n+|K|)^{O_{d,k}(1)}$. The sole promise is an integral algebraic lift at the place of reduction passing Definition~\ref{def:whole} on this base.
\end{prop}
\begin{proof}
Compute $z$ from the input by Theorem~\ref{th:flaglp}. If a vertex vanishes, return zero. Otherwise choose dual bases once by Proposition~\ref{prop:intrinsicfinite}. For the lift $w$ in Theorem~\ref{th:integraldescent}, let $F(c)$ be its contraction with block $c_e$ on each edge. The block projections sum to the identity and opposite basis changes cancel in \eqref{eq:recovermodel}, so
\[
             Z(\bar x)=Z(z)=\sum_c\bar F(c).
\]
Copying the labels before contraction makes $F$ an available integral table. The lift justifies the following two queries. Both are computed from $z$ in the same bases.

\emph{One entry.} Return zero for a zero local restriction. Otherwise split by dimension (Corollary~\ref{cor:evensizes}) and separate unregistered pairs by rank-one cuts. To keep the scalar of a table $T$ with $l$ factors, choose $a$ with $T(a)\ne0$. If $T_j$ is the slice varying factor $j$ alone, then
\[
             T(x)=T(a)^{1-l}\prod_{j=1}^l T_j(x_j).
\]
Multiply the cycle traces and evaluate the registered part by Lemmas~\ref{lem:pairedframes} and~\ref{lem:gauss}. This gives the field element $\bar F(c)$ with its phase.

\emph{Partial assignments.} Let $R(c)$ require nonzero local tables and passing routes in Section~\ref{sec:pushcycles}. This tests all unregistered cycles. A vanishing trace on a registered pure cycle already kills the registered contraction.

By \eqref{eq:phaseunit} a nontrivial character gives zero. Otherwise the normalized registered value times its dual is $|H_c|/D$, a unit. Both are integral by Lemma~\ref{lem:regularcontrol}, so both survive. The scalars in \eqref{eq:normalizedmodel} are units. Hence
\begin{equation}\label{eq:combinedsupport}
      \bar F(c)\ne0\quad\Longleftrightarrow\quad
           R(c)\ \text{ and }\ A(c,-)|_{H_c}=1 .
\end{equation}
Use one variable $c_e$ per edge, also on loops. On a route $v_1,\ldots,v_l$ let $\Lambda_j$ be the map for the incoming and outgoing positions at step $j$. Impose
\[
     q_0=\id,\qquad q_j=\Lambda_j(c_{\partial v_j})\circ q_{j-1}
        \quad(1\le j\le l),\qquad q_l\ \text{passes the closing test}.
\]
Each $q_j$ records the endpoint blocks and prefix map. Quantify only the $q_j$ existentially. Repeated visits to $v$ always read the same tuple $c_{\partial v}$.

Append a letter $s_e$ for each registered choice, using the identity on other positions. The pair $(c_e,s_e)$ has at most $\sum_a(\dim X_{e,a})^2\le d^2$ values. Local word tests enforce $s\in H_c$. Their eigenvalues multiply to $A(c,s)$ because changes of Pauli representatives cancel across each edge. By Proposition~\ref{prop:intrinsicfinite} the block, transition, closing and word tests are supports of integral classical tables. Hence Lemma~\ref{lem:residualpp} supplies common operations, including for the block coordinates obtained by copying.

Apply Lemma~\ref{lem:compilemal} to $R(c)\land s\in H_c$. The prefix variables come last, so projecting them away gives pins on $(c,s)$. Summing over $s$ by Lemma~\ref{lem:chargens} gives pins on \eqref{eq:combinedsupport}. We can now sum the actual entries $\bar F(c)$ by Proposition~\ref{prop:residuealgorithm}.

Choose $p_0(d,k)$ above the excluded primes, the sort sizes and $d^2$. Construct the fixed-degree extension in Proposition~\ref{prop:intrinsicfinite} by enumerating monic polynomials and testing divisors up to half the degree. Its size is $|K|^{O_d(1)}$. Use this one field throughout. It contains the lifts and eigenvalues in Lemma~\ref{lem:pairedframes}, and the phases in Lemma~\ref{lem:gauss} are ratios of entries. Local searches cost $|K|^{O_{d,k}(1)}$ per site and the routes have polynomial total length. The contraction lies in $K$ by \eqref{eq:recovermodel}.
\end{proof}

\begin{lemma}[Exact evaluation by Chinese remaindering]\label{lem:monogenic}
Fix $d,k,b$. Let $h\in\Z[z]$ be monic and squarefree with $1\le\deg h\le b$. On a connected base of dimension at most $d$ and arity at most $k$, give the entries in the power basis of $R=\Z[z]/(h)$. For each irreducible factor of $h$ over $\Q$, suppose the base passes Definition~\ref{def:whole} at one of its roots. We can compute the contraction in $R$ in polynomial time in the graph size and input bit length.
\end{lemma}
\begin{proof}
Let $L$ bound the coefficient bit lengths and $n=|V|$. Each assignment contributes a product of degree at most $bn$. A step of monic division increases the coefficient $\ell^1$-norm by at most a factor $1+\|h\|_1$. Summing at most $d^{|E|}$ products gives a computable bit bound $B=O_{d,k,b}((n+1)(L+1))$, which we take large enough to cover the discriminant too.

Skip $p\le p_0$ and prime divisors of the discriminant. Sieve until the product of the other primes exceeds $2^{B+1}$. Primes up to $O_{d,k}(B)$ suffice. Indeed $\binom{2j}{j}\ge 4^j/(2j+1)$ divides $\operatorname{lcm}(1,\ldots,2j)$ by the factorial valuation formula. Prime powers beyond the first contribute $O(\sqrt j\log j)$ bits and the skipped primes cost at most $B+O_{d,k}(1)$.

For each retained prime, factor $\bar h$ by trial division. Each irreducible factor $u$ divides the reduction of a rational factor with a promised root $\alpha$. The map $\Z[\alpha]\to K=\FF_p[z]/(u)$ sending $\alpha$ to $z$ extends to a place over $\bar K$ by integrality. Thus the same $A_{d,k}$ in Proposition~\ref{prop:goodresidue} applies, with $|K|\le p^b$. Recombine modulo $\bar h$, then recover each coefficient by centered Chinese remaindering.
\end{proof}

%% file: sec/6_main.tex
\subsection{Proof of the main theorem}\label{sec:assembly}\label{proof:whole}

\begin{proof}[Proof of Theorem~\ref{th:whole}]
A failing base gives hardness by Theorem~\ref{cor:balancedcover}, since its covers use only $\F$.

Otherwise every input component passes. Choose an integral primitive element $\alpha$ for the field of entries and $N>0$ with $Nf$ over $\Z[\alpha]$ for every $f\in\F$. This common scaling preserves the rank condition. For a component with $v$ vertices and at least one edge, apply Lemma~\ref{lem:monogenic} with the minimal polynomial of $\alpha$ and divide by $N^v$. Multiply the component values, including isolated scalars and bare circles. All bounds depend only on $\F$.
\end{proof}

%% file: sec/7_criterion.tex
\section{Recognition by quaternary gadgets}\label{sec:fourport}

To recognize the two cases of Theorem~\ref{th:whole}, join ends $1,2$ and $3,4$ of a quaternary gadget $F$. The one-vertex base $B(F)$ has cover values
\begin{equation}\label{eq:twoperm}
       \sum_{a,b\in D^n}\prod_{j=1}^n F(a_j,a_{\pi(j)},b_j,b_{\eta(j)}),
                     \qquad \pi,\eta\in S_n .
\end{equation}
Let $Q(F,G)$ join corresponding ends of $F,G$. Swapping sheets on both loops gives $Q(F,F^\natural)$ with $F^\natural(a,b,c,e)=F(b,a,e,c)$.
\[
\begin{tikzpicture}[baseline=-.6ex,x=1cm,y=1cm,line width=.55pt]
  \draw (-.32,.25) -- (-.71,.25) arc(90:270:.25) -- (-.32,-.25)
    (.32,.25) -- (.71,.25) arc(90:-90:.25) -- (.32,-.25);
  \node[draw,fill=white,minimum width=.68cm,minimum height=.78cm] at (0,0) {$F$};
  \foreach \x/\y/\i in {-.49/.39/1,-.49/-.39/2,.49/.39/3,.49/-.39/4}
      \node[inner sep=1pt] at (\x,\y) {\scriptsize$\i$};
  \node at (0,-.81) {$B(F)$};
  \draw[->] (1.28,0) -- node[above,font=\small]{two sheets} (3.6,0);
  \foreach \y in {-.36,-.12,.12,.36} \draw (4.5,\y)--(6.15,\y);
  \node[draw,fill=white,minimum width=.8cm,minimum height=1cm] at (4.35,0) {$F$};
  \node[draw,fill=white,minimum width=.8cm,minimum height=1cm] at (6.3,0) {$F^\natural$};
  \node at (5.32,-.81) {$Q(F,F^\natural)$};
\end{tikzpicture}
\]

\begin{theorem}[Four-port criterion]\label{th:fourport}
The alphabet passes exactly when $B(F)$ passes for every ordinary quaternary gadget $F$. Equivalently one may test all $Q(F,G)$, or just all $Q(F,F^\natural)$. On failure some fixed $F$ gives $\sharpP$-hardness in \eqref{eq:twoperm}.
\end{theorem}

\subsection{Substituting gadgets}\label{sec:interaction}

Nonzero vertex scalings $c_v$ preserve passing. Choose $\lambda^{|V|}=\prod_v c_v$ and move $c_v/\lambda$ to a root by paired changes along a tree. The common scalar preserves the cones.

\begin{lemma}[Closedness on a fixed base]\label{lem:baseclosed}
On a fixed connected base the passing set is Zariski closed over $\Q$.
\end{lemma}
\begin{proof}
The set is semialgebraic by Corollary~\ref{cor:weakstrong} and Euclidean closed. Indeed minima of converging tuples stay bounded. Any limit is balanced with the limiting invariants and retains the ordinary identities.

Partition into connected real analytic manifolds \cite[Proposition~2.9.10]{BCR}. Each has irreducible complex closure $Y$ by analytic continuation. Over a countable algebraically closed field of definition, Baire's theorem gives a generic point since no proper subvariety contains a relative open set. Its field conjugates pass by Proposition~\ref{prop:rankdrop} and are Euclidean dense in $Y$. Thus $Y$ passes. The reduced echelon bases of equations in each degree are fixed by all automorphisms, hence rational.
\end{proof}

\begin{lemma}[Substitution]\label{lem:substitutioncover}
If expanding the vertices of a base into ordinary gadgets gives passing components, the base passes.
\end{lemma}
\begin{proof}
Suppress identities on consistently oriented paths. Balance the expanded components in the original dimensions and contract back. Internal changes cancel and boundary changes are paired, giving a point of the base orbit closure. Expand each test with adjoints, retaining one type per restored path. Bare circles give scalars and components tensor together. Apply Corollary~\ref{cor:weakstrong} and then Lemma~\ref{lem:ordinarybalance} to pass to a minimum.
\end{proof}

\subsection{Reducing the witness to four free ends}

\begin{lemma}[A single wire]\label{lem:fourport}
An unmatched positive matrix in Lemma~\ref{lem:bundleloss} gives a map $S=\Phi\Psi$ on one physical wire with an eigenvalue in $(0,1)$. For large $j$, $D_j=\mathcal R(S^j)$ violates \eqref{eq:ordinaryidentity} on $1\,|\,2\,|\,34$ and satisfies $D_j^\natural=\overline{D_j}$.
\end{lemma}
\begin{proof}
In Lemma~\ref{lem:bundleloss} the joint minimum tends to zero, yet closing the other two bundles gives the support identity even at the limit. Thus each wire keeps its support. Split off one wire at a time. If all splits were matched, \eqref{eq:matchedgap} would bound the joint minimum below by the product of the individual minima. At a failing split apply the lemma with one wire first. Adjoint preservation in $D_j(a,b,c,e)=S^j(E_{ec})_{ab}$ gives the symmetry, reversing both pairs on a dual wire.
\end{proof}

Put $(A_F)_{ab,ec}=F(a,b,c,e)$. For eigenvalues $\lambda_i$ of $A$ counted with multiplicity, set
\begin{equation}\label{eq:spread}
 L_m(A)=\tr(A^m)\tr(A^{3m})-\tr(A^{2m})^2
        =\sum_{i<j}(\lambda_i\lambda_j)^m(\lambda_i^m-\lambda_j^m)^2 .
\end{equation}

\begin{cor}[A spectral witness]\label{cor:twospectrum}
If a base fails, for each $m\ge1$ some ordinary $F$ has $L_m(A_F)\ne0$ and both $Q(F,F^\natural)$ and $B(F)$ fail.
\end{cor}
\begin{proof}
Apply Lemma~\ref{lem:fourport} to the unmatched matrix from Proposition~\ref{prop:rankdrop}. The transfer of $D_j$ is $S^j$ up to permutation similarity. Its nonnegative spectrum contains one and a smaller positive value, so $L_m>0$. The pair $D_j,\bar D_j$ is balanced and fails by Corollary~\ref{cor:weakstrong}, also after zero extension.

The ends have one type. A basis change $C$ acts by $J\otimes J$ for $J=C\otimes C^{-\T}$, dually on $F^\natural$ and by similarity on $A_F$. By Lemma~\ref{lem:baseclosed} the union of the passing set for $Q(F,F^\natural)$ and the zero set of $L_m(A_F)$ is a closed invariant cone. If it contained all ordinary outputs, it would contain the balanced outputs and their closure, contradicting $D_j$.

Balancing $B(F)$ also balances its two-sheeted lift. Forgetting sheet labels preserves the failing diagram, so $B(F)$ fails.
\end{proof}

\begin{proof}[Proof of Theorem~\ref{th:fourport}]
Lemma~\ref{lem:substitutioncover} gives both tests for a passing alphabet. Otherwise Corollary~\ref{cor:twospectrum} supplies a witness against both. Apply Theorem~\ref{cor:balancedcover} to $B(F)$.
\end{proof}

%% file: sec/7_recognition.tex
\subsection{Finding a smallest witness}\label{sec:recognition}

\begin{lemma}[Equations for one signature]\label{cor:equationdegree}
One can compute homogeneous integer equations for the set $Z_d$ of quaternary signatures $F$ with $B(F)$ passing.
\end{lemma}
\begin{proof}
Impose stationarity in the orbit closure. Zero passes. Otherwise take orthonormal active bases. For Corollary~\ref{cor:weakstrong} test \eqref{eq:ordinaryidentity} only on $1\,|\,2\,|\,34$ of one type with adjoints. Any failure gives an unmatched marginal by Lemma~\ref{lem:ordinaryidentity}, hence a failure on this split by Lemma~\ref{lem:fourport}. The fixed test persists through powers and limits as in Lemma~\ref{lem:ordinaryoperations}.

The defect is linear on three copies and three conjugates grouped as $V_e^{\otimes3}\otimes\bar V_e^{\otimes3}$, with the dual opposite. The construction after Theorem~\ref{th:fixer} gives a finite diagram list per dimension choice. For a size bound embed types and duals as paired summands and use \cite[Theorem~4.22]{CompanionFramework}.

By Lemma~\ref{lem:baseclosed} and scaling, some list of homogeneous integer equations defines the same set. Enumerate lists and test equivalence by real quantifier elimination \cite{BasuReal}.
\end{proof}

\begin{cor}[Recognition at fixed dimension]\label{cor:wholeuniform}
Let $k$ be the maximum of four and the input arities. A smallest four-port witness has at most $k^{O_d(1)}$ vertices, with a computable bound. At fixed $d$ one can decide the condition and find a smallest witness in deterministic polynomial time for dense tables over a supplied common number field of variable degree. For separate minimal polynomials with isolating rectangles and total input size $N$ the bound is $N^{k^{O_d(1)}}$.
\end{cor}
\begin{proof}
Apply \cite[Theorem~4.24]{CompanionFramework} to the equations in Lemma~\ref{cor:equationdegree} using Theorem~\ref{th:fourport}.

A decomposable quaternary passes. A product of pairs retains that form at a balanced limit by closed rank bounds. A singleton forces rank at most one at the opposite loop end. Both leave paths and scalars, passing by Corollary~\ref{cor:weakstrong}. Thus all four ends of a witness lie in one component. Drop detached scalars and expand. Lemma~\ref{lem:substitutioncover} gives a failing graph of the same size.
\end{proof}

%% file: sec/7_classes.tex
\subsection{Pairing and two-wire spectra}\label{sec:links}

\begin{cor}[Pairing and active models]\label{cor:structural}
Pairing odd signatures preserves passing and the minimum vertex cost of a witness, charging two per pair. Let $\mathcal W(z)$ list the connected quaternary gadgets $C$ for which $B(C(z))$ fails. For an even alphabet with active models $z_i$, $\mathcal W(z)=\bigcup_i\mathcal W(z_i)$.
\end{cor}
\begin{proof}
Four free ends leave an even number of odd vertices by the degree sum. Pair them arbitrarily or split each pair \cite[Lemma~2.4]{CompanionFramework}. Outputs and costs agree. Apply Theorem~\ref{th:fourport} and discard detached components.

Every component covering the closure of such a gadget has a branching vertex. By \cite[Theorem~5.1]{CompanionFramework} the original and the sum of active models with multiplicities agree on all covers. Zero-pad and apply Theorem~\ref{th:fixer} to obtain the same closed orbit. Separately balanced summands stay balanced together since tracing out three positions kills cross terms. A connected diagram uses one summand at a time, so \eqref{eq:ordinaryidentity} on three nonempty bundles holds exactly when it holds in each summand. Empty bundles follow by Schmidt decomposition and disconnected diagrams tensor together. Apply Corollary~\ref{cor:weakstrong}.
\end{proof}

\begin{cor}[Two-wire spectra]\label{cor:twowidth}
Suppose all nonzero eigenvalue ratios of ordinary binary transfers are roots of unity. The alphabet passes exactly when the same holds for all ordinary two-wire transfers. On a closed even model whose nonzero binaries form a finite projective group, this is equivalent to finiteness of directions at each fixed arity. With a nonzero branching signature such a model is Turing equivalent to any one active summand.
\end{cor}
\begin{proof}
Lemma~\ref{lem:wordfamilies} gives a common cyclotomic exponent at each fixed width \cite[Proposition~3.6]{CompanionFramework}. At width two this makes \eqref{eq:spread} vanish, giving passing by Corollary~\ref{cor:twospectrum}.

Conversely close a two-wire transfer in order and balance it. The resulting $T$ retains its spectrum by continuity. For the one-wire exponent $m$, $L_m=0$ persists on all single-edge returns, including positive marginals by Lemma~\ref{lem:balancedpowers}. Thus \eqref{eq:spread} makes each nonzero single marginal a normalized projection, preserving its rank at nonzero limits.

For a nontorsion ratio choose an integer weight $w$ separating its eigenvalues. In the substitution after Theorem~\ref{th:wordspan} take $\chi(\lambda)=t^{w(\lambda)}$. Divide by the smallest power and let $t\downarrow0$. Only the least-weight generalized eigenspaces survive, dropping joint rank at fixed separate ranks.

For finite projective groups, \cite[Theorem~6.5]{CompanionFramework} identifies the spectral test with finiteness of directions. Each active summand has the image group and the same finiteness property by \cite[Theorem~6.6]{CompanionFramework}. Apply Theorem~\ref{th:whole}. In the hard case both reduce to $\sharpP$ by clearing denominators and counting positive and negative parts of assignment weights in a fixed integral basis. Coordinates have polynomial bit length.
\end{proof}

%% file: appendix/A_polynomial.tex
\section{Polynomial weights and fixed complex entries}\label{sec:poly}

For signatures of degree at most $h$ in $E[x]$ over a number field we seek all coefficients of $Z_G(x)$, of degree at most $nh$ on $n$ vertices. For entries $wx^c$ the coefficient at $j$ sums weights of total cost $j$.

\begin{prop}[Specialization]\label{prop:polyspec}
For fixed tables in $E[x]$, coefficient output and evaluation at a binary integer reduce to each other in polynomial time with one query. Coefficients also give every fixed algebraic evaluation.
\end{prop}
\begin{proof}
Remove bare circles and clear denominators by $c$ per vertex. Fixed multiplication constants in an integral basis bound the coordinates of $c^nZ_G$ by $C^{n+1}$ for a computable integer $C$. Read them as centered digits at $x=2C^{n+1}+1$. Conversely substitute.
\end{proof}

For the finite tests $P(C)$ in Corollary~\ref{cor:wholeuniform} take $N=\max_{P,C}h\,|V(C)|\deg P$, zero for an empty list. Passing at $N+1$ distinct integers certifies all identities. Otherwise one gadget fails outside at most $N$ integers. For real symmetric signatures with free unaries see \cite{LiSymmetric}.

\begin{cor}[Fixed complex weights]\label{cor:complexall}
With the fixed field presentation below, the same integer tests classify fixed complex weights and polynomial coefficient output over number fields. Failure gives hardness on \eqref{eq:twoperm}.
\end{cor}
\begin{proof}
Over a transcendence basis $t=(t_1,\ldots,t_s)$ clear denominators of a primitive element and of the entries. Write $a(t)\F\subset\Z[t,z]/(h)$ with $a\ne0$ and $h$ monic irreducible in $z$. Output $a^n Z_G$ reduced in $z$. Fixed multiplication gives degrees and coefficient bit lengths $O(n+1)$.

On failure specialize $t$ to integers avoiding zeros of $a$, the discriminant and the norm of a failed test. At every root of $h$ the same gadget fails. Specializing the output thus evaluates hard covers.

If the tests pass, put $t_j=B^{J^{j-1}}$ with $J=O(n+1)$ above all individual degrees and $B$ odd of $O(n+1)$ bits above twice the absolute coefficients of the output, $a$ and the discriminant. In each coefficient of $z$, distinct monomials occupy distinct digits. Thus $a$ and the discriminant stay nonzero. Every root passes by homogeneity. Apply Lemma~\ref{lem:monogenic} once and decode by Proposition~\ref{prop:polyspec}. Fixed $s$ gives polynomial cost. For polynomial tables use $E(t)$ and an integral generator of $E$.
\end{proof}